%% file: conformal_spin_mixing.tex
\documentclass[a4paper,11pt]{article}
\pdfoutput=1
\usepackage{preprint}
\input{macros.tex}
\hypersetup{pdfauthor={Alex Prygarin, Claudelle Capasia Madjuogang Sandeu}}

\title{Mixing of conformal spins by the running coupling in the six-gluon Mandelstam cut of planar QCD}

\author[a]{Alex Prygarin \and Claudelle Capasia Madjuogang Sandeu}
\affiliation[a]{Department of Physics, Ariel University, Ariel 40700, Israel}
\emailAdd{alexanderp@ariel.ac.il (corresponding author: Alex Prygarin)}

\abstract{%
We show that the running coupling mixes conformal spins one and minus one, the two spins that give the fastest growth with energy in the six-gluon Mandelstam cut of planar QCD\@.
In multi-Regge kinematics we compute the matrix element for the rapidity evolution of the exchanged pair of Reggeized gluons, to next-to-leading logarithmic accuracy in the cut.
The spins mix because the scale of the coupling varies with the angle between the two Reggeized gluons' transverse momenta.
The mixing of two states with equal leading-order eigenvalues, one state of each spin, is proportional to the rapidity interval once their common evolution is divided out.
The one-loop beta function and leading-order eigenvalues alone fix the rate of mixing.
One eigenvalue per conformal spin suffices to describe the evolution in planar N=4 super Yang-Mills theory.
In planar QCD the mixing rules out this description beyond leading order when the one-loop beta function is nonzero.
We propose a relation between the six-gluon amplitude and a signed sum of the matrix element over eight configurations of the external transverse momenta.
The spin-changing part of the pair's evolution kernel first enters this sum at three loops, beside impact-factor terms.
The proposed relation and the assumptions stated in the paper allow us to test the sum using only values of the amplitude in the physical region where the cut occurs.
}

\begin{document}
\maketitle

\section{Introduction}
\label{sec:intro}

At high energy the six-gluon amplitude has a contribution in which two Reggeized gluons are exchanged together in the adjoint representation of color.
This contribution is the Mandelstam cut.
Its energy dependence comes from the evolution of the pair in rapidity, generated by the adjoint kernel.
A state of the pair is a harmonic in the angle between the two transverse momenta and in the ratio of their lengths.
The conformal spin counts the harmonics in the angle.
The adjoint kernel of planar $\mathcal N=4$ super Yang-Mills theory has a M\"obius form in which it is diagonal in these states and invariant under conformal transformations in the space of the transverse momenta~\cite{Fadin:2013sta}.
Thus the kernel conserves conformal spin and each state evolves by itself.
One eigenvalue for each spin then suffices, and it depends on the harmonic in the ratio of the lengths.
Fadin and Lipatov~\cite{Fadin:2011we} calculated this eigenvalue at next-to-leading order (NLO).
In QCD, however, the coupling runs and violates conformal invariance at NLO~\cite{Fadin:2012my}.
The running coupling thus restricts the argument for one eigenvalue per spin to leading order in planar QCD\@.

The evolution of a Mandelstam cut whose kernel contains the running coupling first enters planar amplitudes at six gluons.
Indeed, the Mandelstam cut is a Regge cut.
Amplitudes in the planar limit have Regge cuts from six legs on in certain kinematic regions~\cite{Bartels:2008ce,Abreu:2024xoh}, whereas the planar two-to-two amplitude has no Regge cut~\cite{Falcioni:2021dgr}.
The two-loop study of QCD amplitudes in the Regge limit~\cite{Abreu:2024xoh} identifies these planar cuts, whose evolution in QCD is at issue here, as a subject for further work.
The states of conformal spin one and minus one give the fastest growth of the six-gluon cut with energy~\cite{Bartels:2009vkz}, whereas spin zero alone leads for the Pomeron, the color singlet of two Reggeized gluons.
Each harmonic in the ratio of the lengths has a definite frequency in the logarithm of that ratio.
Two states of spins one and minus one have equal leading-order (LO) eigenvalues if these frequencies are equal or opposite.
The harmonics in the ratio are then identical or complex conjugates of each other, respectively.

Caron-Huot~\cite{Caron-Huot:2013fea} obtained the six-gluon Regge cut in a general gauge theory to leading logarithmic accuracy in the cut.
The adjoint kernel of QCD, the octet kernel for three colors, is known at NLO in momentum space~\cite{Fadin:2000kx,Fadin:1998jv,Bartels:2012sw}.
To our knowledge, however, its NLO matrix elements between states of unequal nonzero conformal spins have not been given at nonzero momentum transfer.
For the color singlet a correction linear in rapidity has been found between states of equal LO eigenvalue.
The part of the NLO kernel that violates conformal invariance gives this correction at spin zero for nonzero momentum transfer~\cite{Ross:2008ur}.
A correction of this kind also occurs for zero momentum transfer, where it comes from the running coupling~\cite{Chirilli:2013kca}.
In this paper we derive the element of the NLO adjoint kernel of QCD between the two leading spins at nonzero momentum transfer and the resulting growth with rapidity.

Two of the six gluons are emitted at intermediate rapidities between the two ends of the exchange.
The places of emission are the two production vertices.
We compute the evolution of the pair of Reggeized gluons between these vertices, the two-Reggeon matrix element, to next-to-leading logarithmic (NLL) accuracy in the cut (Sec.~\ref{sec:growth}).
Earlier work in planar $\mathcal N=4$ super Yang-Mills theory gives terms of the cut at two and three loops~\cite{Lipatov:2010qg,Lipatov:2010ad} and studies the form of the NLO eigenvalue~\cite{Bondarenko:2015tba,Bondarenko:2016tws}.
In planar QCD we include the running-coupling terms and a further set of terms in the one-loop vertex for gluon emission.
The coefficient of these further terms depends on the field content of the theory and in QCD is proportional to the number of colors minus the number of flavors.
Both kinds of terms vanish for the field content of planar $\mathcal N=4$ super Yang-Mills theory.
Since amplitude calculations give values at individual points, we form a signed sum of the two-Reggeon matrix element for eight configurations of the six gluons' transverse momenta (Sec.~\ref{sec:projection}).
We choose the signs so that every term of planar $\mathcal N=4$ super Yang-Mills theory cancels through NLL in this sum.
Thus the sum contains only these two kinds of terms.
We propose a relation between the matrix element and the discontinuity of the amplitude in the invariant mass of the two emitted gluons (Sec.~\ref{sec:relation}).

We keep the ratio of flavors to colors fixed in the planar limit.
The calculation applies to multi-Regge kinematics in the Mandelstam region, where the planar six-gluon amplitude has the cut.
We show in Sec.~\ref{sec:running} that the states of conformal spin one and minus one, which give the fastest growth with energy, are mixed by the running coupling.
The reason is that the scale of the running coupling depends on the angle in which the conformal spin counts harmonics.
We take two states, one of each spin, with equal LO eigenvalues.
Because of this equality the changes of spin add up in proportion to the rapidity interval between the emissions once we divide out the common evolution (Fig.~\ref{fig:rate}).
We call the coefficient of this linear term, apart from powers of the coupling, the rate of mixing.
The one-loop beta function and LO eigenvalues determine the rate without any NLO impact factor.
One eigenvalue for each spin gives the evolution of the cut in planar $\mathcal N=4$ super Yang-Mills theory, where this mixing is absent.
In planar QCD the mixing implies that this description is incomplete at NLL whenever the one-loop beta function is nonzero.
The insertion of the kernel element that changes the spin contributes to the signed sum from three loops on, beside impact-factor terms.
The proposed relation and the inputs of Sec.~\ref{sec:relation} on the energy dependence of the amplitude would allow us to use only values in the physical region to test the sum through NLL\@.

\section{Running coupling and conformal spin in the two-Reggeon state}
\label{sec:running}

We first derive how the running coupling in the kernel of the two Reggeized gluons changes the conformal spin and thus mixes the two leading spins.
The kernel alone fixes the rate of this change.
We can therefore defer the impact factors to Sec.~\ref{sec:growth}, where we include the two production vertices.

\begin{figure}[t]
\centering
\includegraphics{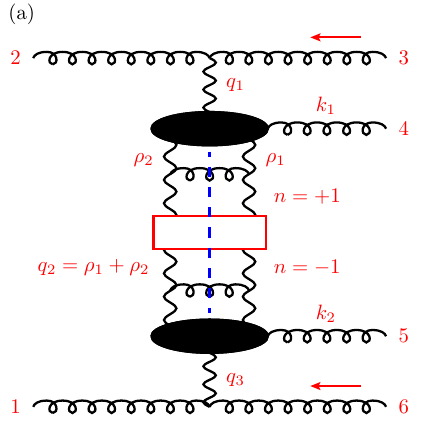}\hfill
\includegraphics{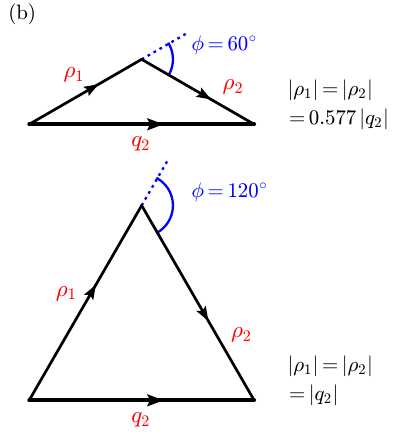}
\caption{%
Panel (a) shows the Mandelstam cut in the planar six-gluon amplitude.
Two Reggeized gluons of transverse momenta $\rho_1$ and $\rho_2$ are exchanged between the production vertices.
The incoming gluons~3 and 6 (arrows) scatter into gluons~2 and 1, respectively.
The outer Reggeized gluons of transverse momenta $q_1$ and $q_3$ end at the vertices that emit gluons~4 and 5 with transverse momenta $k_1$ and $k_2$.
The dashed line crosses the intermediate states in the channel of gluons~4 and 5.
The box denotes one insertion of the running-coupling term in the kernel of the pair.
It changes the conformal spin from $n=-1$ below the box to $n=+1$ above it.
Panel (b) compares the triangles formed by the two momenta of equal moduli and their sum at two angles, on the same scale and at the same momentum transfer.
The angle $\phi$ lies between $\rho_2$ and the dotted extension of $\rho_1$.
The lengths follow from the closed form $|q_2|/(2\cos(\phi/2))$ and are given to three decimals.
}
\label{fig:state}
\end{figure}

Consider the two Reggeized gluons between the production vertices in Fig.~\ref{fig:state}(a).
Their transverse momenta $\rho_1$ and $\rho_2$ can vary even though their sum is fixed.
The sum $q_2=\rho_1+\rho_2$ is the momentum transfer between the emissions of gluons~4 and 5.
The momentum on the side of gluons~4 and 5 in Fig.~\ref{fig:state}(a) is $\rho_1$.
A state of conformal spin $n$ depends on the angle $\phi$ between the two momenta through the phase $e^{in\phi}$.
For equal moduli the momentum triangle gives $|\rho_1|=|\rho_2|=|q_2|/(2\cos(\phi/2))$.
Both momenta get longer as the angle opens, from $\RhoSixty\,|q_2|$ at 60 degrees to $|q_2|$ at 120 degrees (Fig.~\ref{fig:state}(b)).
Thus a scale formed from the two lengths can vary with the angle even at fixed momentum transfer.

The coupling of the two Reggeized gluons runs with the scale of the pair, $|\rho_1||\rho_2|/|q_2|$, formed from both transverse momenta (see the kernel~\eqref{eq:kernel} below).
We hold the momentum transfer and the ratio of the two lengths fixed.
The product of the lengths then grows as the angle opens (Fig.~\ref{fig:state}(b) for equal lengths).
Thus the scale grows with the angle and the coupling depends on it.
To see how the spin changes, consider one harmonic of this angular dependence.
The coupling multiplies the state, so the phase of the harmonic multiplies that of the state.
The conformal spin therefore changes by the order of the harmonic.
In particular, the second harmonic takes spin $-1$ into spin $+1$.
These two spins give the fastest growth with rapidity of all spins.
We choose one state of each spin so that their harmonics in the ratio of the lengths have equal or opposite frequencies.
The two states then have equal LO eigenvalues, as in the Introduction.
The change of spin can occur anywhere between the two emissions.
Since the eigenvalues are equal, a change near one emission has the same weight as a change midway between the emissions.
The changes thus add up in proportion to the rapidity interval relative to the evolution common to the two states.

We derive this change of spin in QCD with $n_f$ massless quark flavors.
We take the planar limit $N_c\to\infty$ at fixed $f=n_f/N_c$.
The six gluons have helicities $1^-2^-3^+4^+5^+6^+$ with all momenta outgoing (see Appendix~\ref{sec:appimpact} for the convention for the emitted helicities).
We use multi-Regge kinematics in the Mandelstam region, with the invariants of Sec.~\ref{sec:relation}.
We keep the leading power in the three large rapidity gaps at fixed nonzero transverse momenta, written as complex numbers.
The two-Reggeon (Mandelstam) cut in the channel of gluons~4 and 5 is due to a pair of Reggeized gluons in the adjoint representation of color, a color octet for three colors.
We take the two Reggeized gluons in the order fixed by the planar partial amplitude, whereas interchanging them gives a different matrix element.
This order is fixed before any projection on definite signature, the symmetry of the amplitude under crossing of the energy variables in a given $t$ channel.
In contrast, the cut at general color in Ref.~\cite{Caron-Huot:2013fea} is that of an amplitude projected on definite signature.

We use dimensional regularization in $D=4+2\epsilon$ dimensions.
The coupling $a=N_c\alpha_s(\mu)/(2\pi)$ is defined in the $\overline{\rm MS}$ scheme at $\mu=|q_2|$.
To obtain $s_{ij}$ we add the momenta of the two gluons specified by the indices and square the sum.
The energy scale in the definition of the rapidity $Y=\log(s_{45}/s_0)$ is given in~\eqref{eq:kin}, and we write $\tau=aY$.
At $L$ loops we count powers relative to the tree amplitude.
The leading logarithmic (LL) terms of the discontinuity in $s_{45}$ are of order $a^LY^{L-1}$ and the NLL terms of order $a^LY^{L-2}$.
These NLL terms of the discontinuity are next-to-next-to-leading logarithmic in the amplitude itself.

The angle and the ratio of lengths that enter the scale are the phase and modulus of one complex variable, the ratio $z$ of the two momenta (Fig.~\ref{fig:state}(b)).
In general a state of the pair is a function $g$ of this ratio.
The harmonics of the Introduction are the eigenfunctions of the LO kernel, states of definite conformal spin $n$ and definite value of the continuous quantum number $\nu$.
The quantum number $\nu$ is real and conjugate to $\log|z|^2$.
We write $d^2z=d\,{\rm Re}\,z\;d\,{\rm Im}\,z$ for the area element and use an overline for complex conjugation.
The transform $(g)_n(\nu)$ gives the component of a state at given values of both quantum numbers.
It is a Fourier transform in $\phi$ and a Mellin transform in $|z|$.
We define the inner product of two states $g_1$ and $g_2$ and the transform by
\begin{equation}
\begin{aligned}
&\rho_1+\rho_2=q_2,\qquad z=\frac{\rho_1}{\rho_2}=|z|\,e^{i\phi},\qquad \langle g_1,g_2\rangle=2\int\frac{d^2z}{|z|^2}\;\overline{g_1}\,g_2,\\
&(g)_n(\nu)=\int\frac{d^2z}{\pi|z|^2}\;|z|^{-2i\nu}\,e^{-in\phi}\,g(z)\,.
\end{aligned}
\label{eq:pair}
\end{equation}
The map $z\to1/z$ takes the state of conformal spin 1 and quantum number $\nu$, written $(1,\nu)$, into the state $(-1,-\nu)$.
We follow the mixing of these two states.

First consider the evolution on either side of a change of spin.
The LO kernel $-aE$ conserves both quantum numbers.
The operator $E$ multiplies each state $(n,\nu)$ by its LO eigenvalue $E_n(\nu)$, so the BFKL eigenvalue is $-aE_n(\nu)$ and the LO evolution is $e^{-\tau E}$.
The eigenvalue is~\cite{Bartels:2009vkz,Fadin:2011we}
\begin{equation}
E_n(\nu)=2\,{\rm Re}\,\psi\Big(1+\frac{|n|}{2}+i\nu\Big)+2\gamma_E-\frac{2|n|}{4\nu^2+n^2}\,.
\label{eq:energy}
\end{equation}
The eigenvalue depends on the absolute value of the spin and is even in the continuous quantum number.
Thus $(1,\nu)$ and $(-1,-\nu)$ have equal eigenvalues at every $\nu$.
The states $(1,\nu)$ and $(-1,\nu)$ also have equal eigenvalues (see Sec.~\ref{sec:growth} for the growth of the mixing with rapidity and the reason we use opposite values of the continuous quantum number there).
The lowest value of $E_n(\nu)$ over all spins and all real $\nu$ is $E_{\pm1}(0)=2-4\log2$.
This minimum is negative, so the LO evolution $e^{-\tau E}$ gives growth with rapidity.
Thus spins $+1$ and $-1$ give the fastest growth.
In comparison, $E_0(\nu)\ge0$ and $E_2(0)=1$.

We denote the NLO term of the adjoint kernel by $K_1$, so that $-E+aK_1$ generates the evolution in $\tau$.
To find the mixing we separate the part diagonal in both quantum numbers from the part $\delta K$ that is not diagonal.
The part $\delta K$ contains the running coupling at the scale of the pair.
It is proportional to $b=(11-2f)/3$, the one-loop coefficient of the beta function divided by the number of colors.
In Appendix~\ref{sec:appkernel} we give the diagonal part and derive $\delta K$ from the published kernels.
We write $m$ for the logarithm of the Reggeon virtualities.
Its argument is the squared scale of the pair in units of the squared momentum transfer.
In $E(mg)$ we multiply the state by $m$ before applying the LO operator.
In contrast, $(Em)$ is the function of $z$ obtained by applying the operator to the logarithm alone.
We find
\begin{equation}
\begin{aligned}
K_1\,g&=\big(\hbox{part diagonal in }n\hbox{ and }\nu\big)+\delta K\,g,\qquad m=\log\frac{|\rho_1|^2|\rho_2|^2}{|q_2|^4},\\
\delta K\,g&=\frac b4\Big[m\,(Eg)+E(mg)-2g\,(Em)\Big]\,.
\end{aligned}
\label{eq:kernel}
\end{equation}
The first two terms in the bracket come from putting one square root of the running coupling on each side of the LO kernel.
Indeed, through the first correction the coupling at the scale of the pair is $a-\frac b2\,a^2\,m$.
The third term is local, a function of $z$ multiplying the state.
To see what fixes it we start with the constant state annihilated by the LO kernel.
We measure the coupling at the scale of the pair in units of $a$ and multiply the constant by the square root of this ratio.
The resulting state is $1-\frac{ab}{4}\,m$ through first order.
By gluon Reggeization the octet kernel multiplies this state by the gluon trajectory (Eqs.~(4.19) and (5.4) of Ref.~\cite{Fadin:2015zea}).
We subtract the trajectory, so the kernel must annihilate this state to first order in $a$, a condition that fixes the local term.
Equation~\eqref{eq:kernel} is in the M\"obius form.
In this form the kernel of planar $\mathcal N=4$ super Yang-Mills theory is invariant under M\"obius transformations in the momentum space and conserves conformal spin~\cite{Fadin:2013sta}.
The published octet kernel of QCD is written in a different form, the standard form.
The state in Ref.~\cite{Fadin:2015zea} is also in the standard form and becomes the state above upon transformation to the M\"obius form.

We derive the coefficient of $f$ in $\delta K$, and hence in the matrix element~\eqref{eq:element} and the rate, from quark loops alone (Appendix~\ref{sec:appkernel}).
For this coefficient the condition that the kernel annihilate the state involves only the quark-loop part of the state.
The pure Yang-Mills part, however, depends on two published inputs in addition to the condition on the state.
We renormalize the real emission part of the octet kernel, Eq.~(16) of Ref.~\cite{Fadin:2000kx}, in the $\overline{\rm MS}$ scheme.
We also use Eq.~(51) of Ref.~\cite{Fadin:2013sta}, which relates the standard and M\"obius forms in planar $\mathcal N=4$ super Yang-Mills theory.
The NLO eigenvalue calculated by Fadin and Lipatov~\cite{Fadin:2011we} and the M\"obius form of the kernel in Ref.~\cite{Fadin:2013sta}, which is diagonal in both quantum numbers, both apply to that theory.
Neither result contains a term proportional to $b$.
In planar QCD the running coupling gives the term $\delta K$ in~\eqref{eq:kernel}.

For the rate we need the element of $\delta K$ between the two leading spins.
We first take an initial state $(l,\nu')$ and a final state $(n,\nu)$ that differ in spin or in the value of the continuous quantum number.
The indices of the final state come first.
Each angular harmonic of the logarithm changes the spin by its order.
Hence only the harmonic of order $n-l$ contributes.
The logarithm also depends on the ratio of the two lengths, so multiplication by it changes the continuous quantum number as well.
The weight for a change by $\nu-\nu'$ is the transform of this harmonic, $8(-1)^{n-l}/[4(\nu-\nu')^2+(n-l)^2]$.
The element of $\delta K$ between the two states is a density in $\nu'$ of the initial state, with measure $d\nu'/(2\pi)$.
In the M\"obius form we obtain for unequal spins the spin-changing matrix element
\begin{equation}
(\delta K)_{nl}(\nu,\nu')=\frac{2b\,(-1)^{n-l}}{4(\nu-\nu')^2+(n-l)^2}\,\Big[E_n(\nu)+E_l(\nu')-2E_{n-l}(\nu-\nu')\Big],\qquad n\neq l,
\label{eq:element}
\end{equation}
where each term of~\eqref{eq:kernel} gives one eigenvalue in the bracket.
Equation~\eqref{eq:element} holds for all unequal spins, so it includes the transitions between the two leading spins and spin zero through the first harmonic.
Near $\nu=0$ the LO eigenvalue is negative for the leading spins and nonnegative for spin zero.
Since these eigenvalues differ, the changes of spin do not add up in proportion to the rapidity interval in this region.
Consider a transition between a leading spin and spin zero with one insertion of $\delta K$.
Near $\nu=0$ the corresponding element of the evolution has the same leading exponential as the element between the two leading spins.
It lacks the extra factor of the rapidity interval, however, so such transitions do not lead.

We now consider the mixing of the states $(1,\nu)$ and $(-1,-\nu)$.
We work in the planar limit to first order in the coupling at fixed $\tau$ and denote terms of second order in this expansion by $O_\tau(a^2)$.
The element we seek describes the evolution from $(-1,-\nu)$ to $(1,\nu)$ over the interval $\tau$ with the kernel through NLO\@.
It is a density with the measure used in~\eqref{eq:element}.
Consider a change of spin at a position $\tau'$ in the interval $\tau$.
The initial state evolves at LO up to that point, where $\delta K$ changes it into the final state.
The final state then evolves at LO over the rest of the interval.
Only $\delta K$ contributes since the diagonal part of $K_1$ has no element between different spins.
The rate $S(\nu)$ is the element of $\delta K$ from $(-1,-\nu)$ to $(1,\nu)$.
Integrating over the position of the change, we find
\begin{equation}
\begin{aligned}
\big[e^{\tau(-E+aK_1)}\big]_{1,-1}(\nu,-\nu)&=a\int_0^\tau\!d\tau'\,e^{-(\tau-\tau')E_1(\nu)}\,S(\nu)\,e^{-\tau'E_{-1}(-\nu)}+O_\tau(a^2)\\
&=a\,\tau\,e^{-E_1(\nu)\tau}\,S(\nu)+O_\tau(a^2),\\
S(\nu)&=(\delta K)_{1,-1}(\nu,-\nu)=b\,\frac{E_1(\nu)-E_2(2\nu)}{1+4\nu^2}\,.
\end{aligned}
\label{eq:slope}
\end{equation}
Since the LO eigenvalues are equal, the product of the two exponentials is independent of the position of the change.
Each position thus has the same weight, and the integral gives the factor $\tau$ beside the common evolution $e^{-E_1(\nu)\tau}$ in the second line.
For unequal eigenvalues the same integral gives the last term of~\eqref{eq:oneinsertion}.

\begin{figure}[t]
\centering
\includegraphics{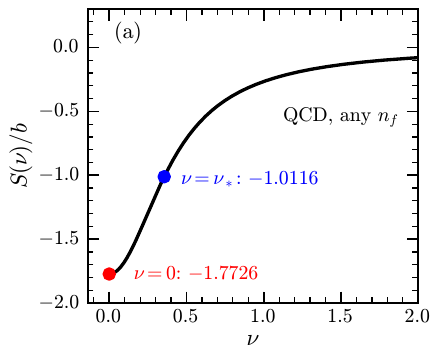}\hfill
\includegraphics{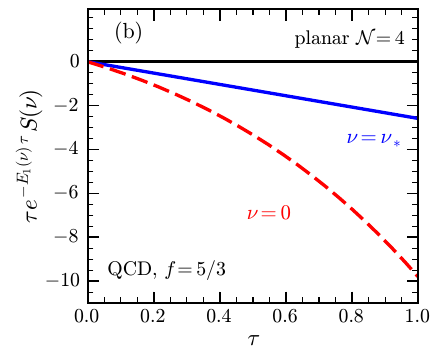}
\caption{%
The state of the two Reggeized gluons evolves from $(-1,-\nu)$ to $(1,\nu)$, where the entries give the conformal spin and the value of the continuous quantum number.
We take the planar limit and work to first order in the coupling at fixed $\tau$, the product of coupling and rapidity.
Panel (a) gives the rate $S(\nu)$ divided by $b$ against $\nu$.
Here $b$ is the one-loop coefficient of the beta function divided by the number of colors.
The points mark $\nu=0$ and $\nu_*$, the positive zero of the LO eigenvalue.
Panel (b) gives the element~\eqref{eq:slope} divided by the coupling against $\tau$ for five flavors, $f=5/3$.
The element is a density in $-\nu$, the continuous quantum number of the initial state $(-1,-\nu)$.
The solid line for $\nu_*$ is straight because the common exponential equals one there.
Its slope is the rate $\SlopeNfShort$ at $\nu_*$.
The dashed curve is for $\nu=0$ and the horizontal line for planar $\mathcal N=4$ super Yang-Mills theory.
In both panels we evaluated the closed forms~\eqref{eq:energy} and~\eqref{eq:slope} at 30-digit working precision.
}
\label{fig:rate}
\end{figure}

The rate in~\eqref{eq:slope} involves the second harmonic of the logarithm, since~\eqref{eq:element} has $n-l=2$ and $\nu-\nu'=2\nu$ for these states.
Its transform gives the factor $1/(1+4\nu^2)$ in~\eqref{eq:slope}.
The terms with the LO operator on either side of the logarithm give $E_1(\nu)$, while the local term gives $-E_2(2\nu)$.
Since the exchange of the two Reggeized gluons starts with one power of the coupling, the rate first enters the two-Reggeon matrix element at three loops, at order $a^2\tau=a^3Y$.
The difference of the two LO eigenvalues in the numerator of~\eqref{eq:slope} lies below the negative number $2-4\log2$ for every real value of the continuous quantum number (Appendix~\ref{sec:appkernel}).
The rate is therefore negative for $b>0$.
Its computed magnitude decreases over $0\le\nu\le2$ (Fig.~\ref{fig:rate}(a)).
The factor $b$ makes the rate vanish with the one-loop beta function.
It also vanishes in planar $\mathcal N=4$ super Yang-Mills theory, where there is no running-coupling term.
We obtain the rate in closed form at $\nu=0$, where the LO eigenvalue is lowest.
We also evaluate it at $\nu_*$, the only positive zero of $E_1$, which we find numerically.
The two values are
\begin{equation}
\begin{aligned}
S(0)&=-(4\log2-1)\,b,\\
S(\nu_*)&=-\frac{E_2(2\nu_*)}{1+4\nu_*^2}\,b=\SlopeVstarB\,b,\qquad E_1(\nu_*)=0,\quad \nu_*=\Vstar.
\end{aligned}
\label{eq:slopevalue}
\end{equation}

The common exponential equals one at the zero of the LO eigenvalue, so the element~\eqref{eq:slope} itself grows in proportion to the rapidity interval there (Fig.~\ref{fig:rate}(b)).
We now consider the element of the evolution between the two leading states at a realistic coupling.
Three colors and five flavors give the planar value $f=5/3$.
For $\alpha_s=\InputAlphaS$ we have $a=\SizeCouplingPhys$.
A rapidity interval $Y=4$ then gives $\tau=\SizeTauPhys$.
We evaluate~\eqref{eq:slope} to first order at fixed $\tau$ for the states at $\nu=0$.
The element relative to their common evolution is $a\,\tau\,S(0)=\SizeLinearPhysShort$.
Including the common exponential gives $\SizeElementPhysShort$ for the element itself.
Both values are densities in the continuous quantum number of the initial state.

The form of the kernel is a choice, since a similarity transformation can move NLO terms between the kernel and the impact factors.
The rate is unchanged provided the transformation is regular where the two LO eigenvalues coincide and we change the impact factors together with the kernel.
To see why, consider the operator that defines the transformation, its generator.
Besides changing both impact factors, the transformation adds to the kernel the commutator of this generator with the LO operator (Appendix~\ref{sec:appkernel}).
Between two states the element of the commutator is the difference of their LO eigenvalues times the element of the generator.
The difference vanishes for our two states, while regularity makes the element of the generator finite.
Thus the element of the commutator vanishes and the rate is unchanged.
In particular, the M\"obius and standard forms differ by such a transformation.
The element~\eqref{eq:similarityN4} of their difference between states of different conformal spin vanishes at equal eigenvalue, so both forms give the same rate.
For $b\neq0$ no bounded generator (even one that is not regular at equal eigenvalue) can remove $S(0)$, the value of $S(\nu)$ at the minimum of the LO eigenvalue, when we change the impact factors together with the kernel (Appendix~\ref{sec:appkernel}).

We have derived the part $\delta K$ of~\eqref{eq:kernel} that is not diagonal in both quantum numbers and its element~\eqref{eq:element} between different spins.
The element between states of equal eigenvalue gives the first-order evolution~\eqref{eq:slope}, with the values~\eqref{eq:slopevalue}.
The kernel fixes the rate in~\eqref{eq:slope} independently of the regular similarity transformations considered here.
In the next section we put this evolution between the two production vertices of gluons~4 and 5.

\section{Linear growth of the mixing in the Mandelstam cut}
\label{sec:growth}

In the cut the evolution of Sec.~\ref{sec:running} takes place between the two production vertices of gluons~4 and 5.
Each vertex introduces an impact factor whose NLO term could affect the growth of the mixing.
We follow the NLO terms of the impact factors through the evolution and show that once the common evolution is taken out, they change only a term independent of the rapidity interval.
Thus the rate of growth in the cut follows from the kernel alone.

Let $q_1$ and $q_3$ be the transverse momenta of the two outer Reggeized gluons in Fig.~\ref{fig:state}(a).
The production vertex $A$ emits gluon~4 with transverse momentum $k_1=q_1-q_2$ and vertex $B$ emits gluon~5 with $k_2=q_2-q_3$.
At each vertex we take a complex ratio of the emitted momentum to the momentum of the outer Reggeized gluon.
Its modulus compares the two lengths and its phase gives the angle between the momenta in the chosen orientation.
We fix the signs of the ratios and define their combination $w$ and the energy scale for the rapidity by
\begin{equation}
p_A=-\frac{k_1}{q_1},\qquad p_B=\frac{k_2}{q_3},\qquad w=-\frac{p_A}{p_B},\qquad Y=\log\frac{s_{45}}{s_0},\qquad s_0=\frac{|q_1q_3k_1k_2|}{|q_2|^2}\,.
\label{eq:kin}
\end{equation}
We take $p_A\neq p_B$ and exclude zero and minus one for each ratio.
Thus the two emitted momenta, their sum and the momentum transfer between the emissions must all be nonzero.
This choice of energy scale makes the matrix element of planar $\mathcal N=4$ super Yang-Mills theory depend only on $w$ and the rapidity through NLL, a property we use in Sec.~\ref{sec:projection}.

At each production vertex an outer Reggeized gluon turns into the emitted gluon and the pair exchanged in the cut.
The Reggeon-gluon impact factor describes this transition~\cite{Fadin:2014gra}.
To follow the evolution of the pair between the two vertices we use the two-Reggeon matrix element.
The inner product~\eqref{eq:pair} joins the impact factor at vertex $A$ to the evolution of Sec.~\ref{sec:running} and the impact factor at vertex $B$.
This form of the matrix element enters the discontinuity in $s_{45}$ in planar $\mathcal N=4$ super Yang-Mills theory~\cite{Fadin:2014yxa}.
Fadin and Fiore~\cite{Fadin:2015oda} evaluated it for that theory.
For planar QCD we take out the outer and central Regge trajectories.
We divide each impact factor by the Reggeon-Reggeon-gluon (Lipatov) vertex for the emitted gluon through one loop.
The Born term of the quotient is the Born impact factor $\chi_p$, where $p$ is the momentum ratio at the vertex.
The one-loop term of the quotient is the NLO impact factor $\chi_{1,p}$ given in~\eqref{eq:ends}.
We use the M\"obius form for the kernel and both impact factors.
At fixed $\tau$ the matrix element is
\begin{equation}
\begin{aligned}
&a\big\langle\chi_A+a\,\chi_{1,A},\;e^{\tau(-E+aK_1)}(\chi_B+a\,\chi_{1,B})\big\rangle=a\big\langle\chi_A,e^{-\tau E}\chi_B\big\rangle+a^2H(\tau)+O_\tau(a^3),\\
&\chi_p(z)=\frac{1}{1-z/p},\qquad \chi_A=\chi_{p_A},\qquad \chi_B=\chi_{p_B}\,.
\end{aligned}
\label{eq:matrixelement}
\end{equation}
The coefficients of the first and second powers of the coupling are the LL function and the NLL function $H$, respectively.
The NLL function contains the terms with one NLO impact factor and the term with one insertion of the NLO kernel between Born impact factors.

The LL term of~\eqref{eq:matrixelement} depends only on $w$ and $\tau$.
Indeed, the Born impact factors depend on $z/p_A$ and $z/p_B$, respectively.
The substitution $z\to zp_B$ leaves both the measure in~\eqref{eq:pair} and the LO kernel unchanged.
It removes the momentum ratio at vertex $B$ from its impact factor and leaves only $p_A/p_B$ at vertex $A$.
The inner product has a singular end point, so both the LL and the NLL function need a prescription for their spin-zero part (Appendix~\ref{sec:appimpact}, Eq.~\eqref{eq:prescription}).
This part is absent both in the component below, with two nonzero spins, and in the sum over eight configurations of Sec.~\ref{sec:projection}, which keeps only odd spins.

The element~\eqref{eq:slope} connects states of definite $n$ and $\nu$, whereas the matrix element~\eqref{eq:matrixelement} depends on the external momenta.
The Born impact factor depends on $z/p$ alone.
We can therefore expand the dependence on $p$ in the same harmonics as the dependence on $z$.
In the transforms $(\chi_p)_n(\nu)$ of the Born impact factors, $n$ specifies the harmonic in the phase of $p$ and $\nu$ the harmonic in its modulus.
Each harmonic in $p$ selects the state $(n,\nu)$ of the pair with the same quantum numbers.
We denote by $H\big|_{nl}$ the component of the NLL function for two conformal spins after integration over $\nu$ and $\nu^\prime$.
Here $n$ refers to the angle of $p_A$ and $l$ to that of $p_B$.
We take both spins nonzero to avoid the spin-zero part and unequal to remove the part of the NLO kernel diagonal in both quantum numbers.
We define the component $\mathcal H_{nl}(\nu,\nu^\prime;\tau)$ at fixed values of the two continuous quantum numbers by dividing out the transforms of the Born impact factors,
\begin{equation}
H\big|_{nl}=\int d\nu\,\frac{d\nu'}{2\pi}\;\overline{(\chi_A)_n(\nu)}\;\mathcal H_{nl}(\nu,\nu';\tau)\;(\chi_B)_l(\nu'),\qquad (\chi_p)_n(\nu)=\frac{|p|^{-2i\nu}\,e^{-in\arg p}}{n/2-i\nu}\,.
\label{eq:density}
\end{equation}
This function is a distribution at $\nu^\prime=\nu$, so we keep the two continuous quantum numbers fixed at different values.

Consider the term $\langle\chi_{1,A},e^{-\tau E}\chi_B\rangle$ of the NLL function.
The NLO impact factor of vertex $A$ acts once at one end of the interval, while the state selected by the Born impact factor of vertex $B$ evolves at LO over the entire interval.
We take the component $\mathcal H_{1,-1}(\nu,-\nu;\tau)$.
The contribution of this term is then $e^{-E_1(\nu)\tau}$ times its value at $\tau=0$.
The term with the NLO impact factor of vertex $B$ has the same exponential because the LO eigenvalues are equal.
The change of spin in Sec.~\ref{sec:running}, however, can occur anywhere in the interval and thus gives the additional factor $\tau$ in~\eqref{eq:slope}.
The impact-factor terms have no such factor.
Adding the three terms, we find through NLL
\begin{equation}
\mathcal H_{1,-1}(\nu,-\nu;\tau)=e^{-E_1(\nu)\tau}\Big[\mathcal H_{1,-1}(\nu,-\nu;0)+S(\nu)\,\tau\Big],\qquad \nu\neq0.
\label{eq:linearlaw}
\end{equation}
The constant in the bracket is the value of the component at zero rapidity interval.
It contains both NLO impact factors, whereas the rate $S(\nu)$ of~\eqref{eq:slope} contains neither.
The restriction $\nu\neq0$ comes from the term in the NLO impact factor proportional to the number of colors minus the number of flavors (Appendix~\ref{sec:appimpact}, Eqs.~\eqref{eq:ends} and~\eqref{eq:matter}).
We take the soft limit of the outer Reggeized gluon at either production vertex, holding fixed the ratio $z/p$ on which the Born impact factor depends.
In this limit the term in the NLO impact factor at that vertex retains a harmonic of order two in the phase of the momentum ratio $p$.
Thus the impact-factor terms for spins differing by two units are singular at $\nu^\prime=\nu$ when the numbers of colors and flavors differ, whereas the kernel element is smooth there for any number of flavors.
The value $\nu^\prime=-\nu$ coincides with $\nu$ only at $\nu=0$, which~\eqref{eq:linearlaw} therefore excludes.
The LO eigenvalue is lowest there.
In Appendix~\ref{sec:appkernel}, Eq.~\eqref{eq:threshold}, we average the kernel element between the two leading spins over a narrow wave packet in $\nu$ and in $\nu^\prime$ about this minimum.
The same term of the NLO impact factor would be singular at every $\nu$ for the states $(1,\nu)$ and $(-1,\nu)$ of Sec.~\ref{sec:running}.
We therefore give~\eqref{eq:linearlaw} for $\nu^\prime=-\nu$.

To obtain the rate through NLL we need no separate knowledge of the impact-factor terms.
Indeed, only the constant and the rate enter the bracket in~\eqref{eq:linearlaw}, so the component at two rapidities determines both at fixed $\nu\neq0$.
At fixed order we can instead expand the component in $\tau$.
Adding $E_1(\nu)$ times the constant to the coefficient of $\tau$ gives the rate.
The coefficient alone gives $S(\nu_*)$ since the exponential equals one at $\nu_*$.
Counting the overall coupling in~\eqref{eq:matrixelement}, we obtain this coefficient from the three-loop single logarithm of order $a^3Y$.
The three-loop value of the sum over eight configurations in Sec.~\ref{sec:projection}, however, contains terms with one NLO impact factor beside the insertion of $\delta K$.

We have derived the rapidity dependence~\eqref{eq:linearlaw} of the component~\eqref{eq:density} by putting the evolution between the two production vertices in~\eqref{eq:matrixelement}.
In the bracket, which is linear in $\tau$, the NLO impact factors change the constant while the coefficient of $\tau$ is the rate of~\eqref{eq:slope}.
Extracting this component requires the dependence on both angles and both moduli over a continuum of external momenta at fixed rapidity.
In the next section we work with a finite number of points.

\section{The signed sum over eight configurations of the transverse momenta}
\label{sec:projection}

The component of Sec.~\ref{sec:growth} requires a continuum of external momenta, while amplitude calculations give values at individual points.
To select changes of conformal spin we take a signed sum of the NLL function in the two-Reggeon matrix element~\eqref{eq:matrixelement} over eight configurations of the transverse momenta specified by the two ratios.
All terms of planar $\mathcal N=4$ super Yang-Mills theory cancel through NLL in this combination, which we compute at two loops and at three loops.

We want to keep the component with spins $(+1,-1)$ and the one with the reverse pair $(-1,+1)$.
We take $|p_A|=|p_B|=1$, so the phases $\phi_A$ and $\phi_B$ specify a configuration.
Three successive shifts of both angles by 90 degrees give four values, which we take with alternating signs.
Since the difference of the angles stays fixed, any function of $p_A/p_B$, hence of $w$, has four equal values and cancels.
Such functions include the LL term and, for the energy scale of~\eqref{eq:kin}, every term of planar $\mathcal N=4$ super Yang-Mills theory through NLL (Sec.~\ref{sec:growth}).
A component with $n-l=2$, however, changes sign at each of these shifts.
Thus the four contributions of the pair $(+1,-1)$ add.
For each $\phi_A$ we take two values of $\phi_B$, 90 degrees above and below $\phi_A$.
We give these two values opposite signs to cancel terms from one vertex alone.
All eight configurations share one rapidity and one $|q_2|$, hence one coupling.
Let $C$ be any function of the two ratios.
We change the sign at each shift of both angles by 90 degrees and between the two values of $\phi_B$.
The signed sum $\mathfrak B$ at unit moduli is the alternating sum of $C$ over the eight configurations,
\begin{equation}
\begin{aligned}
&\mathfrak B\,C=-\frac18\sum_{\phi_A,\phi_B}\cos(\phi_A+\phi_B)\;C\big(e^{i\phi_A},e^{i\phi_B}\big),\\
&\phi_A\in\Big\{\frac{\pi}{4},\frac{3\pi}{4},\frac{5\pi}{4},\frac{7\pi}{4}\Big\},\quad \phi_B=\phi_A\pm\frac{\pi}{2}\,.
\end{aligned}
\label{eq:projection}
\end{equation}
We start at 45 degrees because the components for $(+1,-1)$ and $(-1,+1)$ then enter with the same real factor.
For any pair the factor multiplying its component is given in Appendix~\ref{sec:appimpact}, Eq.~\eqref{eq:selection}.

\begin{figure}[t]
\centering
\includegraphics{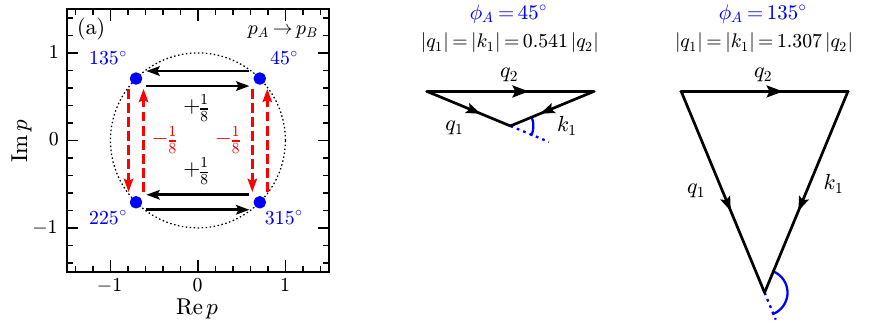}\par\medskip
\includegraphics{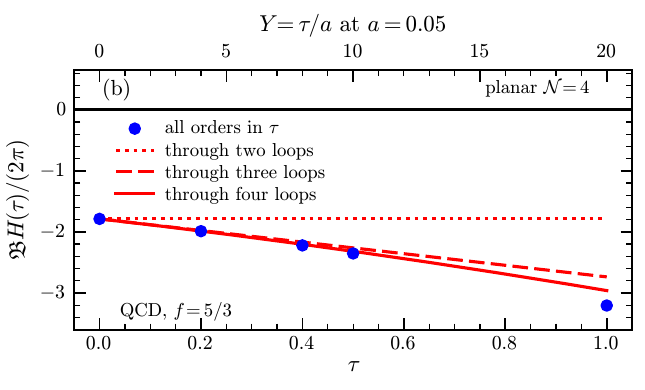}
\caption{%
We take the signed sum~\eqref{eq:projection} of the NLL function $H$ of~\eqref{eq:matrixelement} in the planar limit at unit moduli.
Panel (a) shows the eight configurations on the left, where $p$ on the axes stands for both ratios $p_A$ and $p_B$ of~\eqref{eq:kin}.
The four values of $\phi_A$ give the positions of $p_A$ at 45, 135, 225 and 315 degrees.
Each arrow runs from $p_A$ to $p_B$ and is solid for a positive weight and dashed for a negative weight.
The triangles on the right show $q_1=q_2+k_1$ at the production vertex of gluon~4.
Both triangles, for $\phi_A$ equal to 45 and 135 degrees, use the same scale and the same $q_2$.
The angle between $-k_1$ and the dotted extension of $q_1$ is $\phi_A$, the phase of $p_A$.
The sides $q_1$ and $k_1$ have the same length, given by the closed form $|q_2|/(2\cos(\phi_A/2))$.
The panel gives the lengths to three decimals.
Panel (b) gives $\mathfrak BH(\tau)/(2\pi)$ against $\tau$ from 0 to 1 for $f=5/3$.
The circles give the signed sum to all orders in $\tau$, computed in double precision with a damping factor in the sums over conformal spins and the integrals over the continuous quantum numbers (Appendix~\ref{sec:appimpact}).
The curves give the expansion~\eqref{eq:values} through two loops (dotted), through three loops (dashed) and through four loops (solid).
The coefficient of $\tau^2$ for the solid curve is $\UnitConnFourNfShort$.
The line at zero is for planar $\mathcal N=4$ super Yang-Mills theory, where the signed sum vanishes through NLL\@.
The bracket in~\eqref{eq:linearlaw} is linear in $\tau$ for one component, whereas the signed sum at fixed momenta does not grow in proportion to $\tau$.
}
\label{fig:signedsum}
\end{figure}

The shifts alone would keep some functions of one ratio, for example $p_A^2$, which changes sign at each shift.
We remove such terms because they arise from the choice of energy scale (see below) and from the exchange of Regge poles in the amplitude (Sec.~\ref{sec:relation}).
The two values $\phi_B=\phi_A\pm\pi/2$ enter with opposite signs for each of the four values of $\phi_A$, so a function of $p_A$ alone cancels.
Each value of $\phi_B$ occurs with two values of $\phi_A$ that have opposite weights, so a function of $p_B$ alone cancels too.
The factor $-\frac18\cos(\phi_A+\phi_B)$ in~\eqref{eq:projection} gives each configuration weight $+\frac18$ or $-\frac18$.
Figure~\ref{fig:signedsum}(a) gives the signs of the weights of the eight configurations.

The signed sum keeps transitions for some pairs of distinct odd spins.
In the components~\eqref{eq:density} the opposite signs for the two values of $\phi_B$ select only odd values of $l$.
The signs that alternate with each shift then require $n-l\equiv2\ ({\rm mod}\ 4)$, so $n$ is odd too (Appendix~\ref{sec:appimpact}).
The allowed pairs include $(\pm1,\mp1)$, $(3,1)$, $(1,3)$, $(-1,-3)$, $(-3,-1)$, $(\pm3,\mp3)$ and pairs of higher spins.
The sum detects changes between the two leading spins but does not isolate the pair $(+1,-1)$.

Consider the part of the NLO impact factor $\chi_{1,p}$ of~\eqref{eq:ends} that depends only on $z/p$.
By the change of variable of Sec.~\ref{sec:growth} this part gives a function of $w$ in the matrix element, so the signed sum removes it.
We separate the terms that contribute by writing
\begin{equation}
\chi_{1,p}=\frac14\Big[v_p-b\,m\,\chi_p\Big]+\big(\hbox{a function of }z/p\hbox{ alone}\big)\,.
\label{eq:reducedimpact}
\end{equation}
The term $-\frac b4\,m\,\chi_p$ comes from the square root of the coupling at the scale of the pair, which also enters on each side of the kernel in Sec.~\ref{sec:running}.
Here the first-order correction to this square root multiplies the Born impact factor.
The other contribution to the two-loop value of the signed sum comes from $v_p$ (Appendix~\ref{sec:appimpact}).
It contains the terms with $b$ and $d=(1-f)/3$ from the one-loop Reggeon-Reggeon-gluon vertex.
Both $b$ and $d$ depend on the flavor content through $f$, but $d$ enters only through the impact factors.
There is no term with $d$ in~\eqref{eq:element}, so the rate depends on the flavor content through $b$ alone.
Planar $\mathcal N=4$ super Yang-Mills theory has neither the terms with $b$ nor those with $d$ in~\eqref{eq:reducedimpact}.

At $\tau=0$ the NLL function comes from the NLO impact factors alone, since there is no interval over which to integrate a kernel insertion.
In the signed sum the first derivative at this point contains both an insertion of $\delta K$ between Born impact factors and the LO evolution of the terms with one NLO impact factor.
Including the overall coupling in~\eqref{eq:matrixelement}, we find that the value contributes at order $a^2$ (two loops) and the derivative at order $a^3Y$ (three loops).
We obtain
\begin{equation}
\begin{aligned}
\mathfrak BH(0)&=\mathfrak B\big\{\langle\chi_{1,A},\chi_B\rangle+\langle\chi_A,\chi_{1,B}\rangle\big\},\\
\mathfrak BH'(0)&=\mathfrak B\big\{\langle\chi_A,\delta K\chi_B\rangle-\langle\chi_{1,A},E\chi_B\rangle-\langle\chi_A,E\chi_{1,B}\rangle\big\}\,.
\end{aligned}
\label{eq:projected}
\end{equation}
A similarity transformation of Sec.~\ref{sec:running} changes the division of the three-loop coefficient between kernel and impact factors, while their sum in the second line stays the same.

We compute the coefficients~\eqref{eq:projected} in the planar limit for the helicities of Sec.~\ref{sec:running}.
We take unit moduli and the angles in~\eqref{eq:projection}.
The part of the three-loop coefficient independent of $f$ requires both published inputs of Sec.~\ref{sec:running} and the condition that, to first order in $a$, the kernel annihilates the state given there.
We use the method of Appendix~\ref{sec:appimpact} and find after factoring out $2\pi$
\begin{equation}
\begin{aligned}
\mathfrak BH(\tau)=2\pi\Bigl\{&\bigl(\UnitConnGlue+\UnitConnFlav\,f\bigr)\\
&+\bigl(\UnitConnThreeGlue+\UnitConnThreeFlav\,f\bigr)\,\tau+O(\tau^2)\Bigr\}\,.
\end{aligned}
\label{eq:values}
\end{equation}

In the braces in~\eqref{eq:values} the part independent of $\tau$ is the two-loop term.
The coefficient of $\tau$ is the three-loop coefficient, and both expressions include their terms in $f$.
For five flavors, $f=5/3$, we find $\UnitConnTargetShort$ and $\UnitConnThreeNfShort$, respectively.
The two-loop term is $\UnitConnTwoB\,b+\UnitConnTwoD\,d$.
Its closed form follows from~\eqref{eq:parts} upon division by $2\pi$.
The terms with $b$ come from both contributions in~\eqref{eq:reducedimpact} and account for $\UnitShareB$ percent of the two-loop value of the signed sum for five flavors.
Yet the two-loop value of the signed sum as a function of $f$ is not proportional to $b$, since the terms with $d$ in~\eqref{eq:reducedimpact} give a nonzero sum even at $f=11/2$, where $b=0$.

For five flavors we compute the two contributions to the coefficient of $\tau$ inside the braces in~\eqref{eq:values}.
We use the M\"obius form of the kernel and of both impact factors.
The first term in the second line of~\eqref{eq:projected}, the insertion of $\delta K$ between Born impact factors, gives $\UnitInsThreeNf$.
The other two terms in that line, each with one NLO impact factor, give a sum of $\UnitImpThreeNf$, opposite in sign to the contribution of the insertion.
The insertion involves all pairs of unequal odd spins that the signed sum keeps.
For each pair we integrate over the continuous quantum numbers of both states and multiply the resulting component by the pair's factor before summing.
The three-loop coefficient for five flavors in the M\"obius form thus comes mainly from elements of $\delta K$ that change the conformal spin.
Equation~\eqref{eq:linearlaw} gives a linear dependence on the rapidity interval for the component $\mathcal H_{1,-1}(\nu,-\nu;\tau)$ at fixed nonzero $\nu$ once we divide out the common exponential.
The signed sum at fixed momenta, however, involves integrals over the continuous quantum numbers of both states even for the two leading spins.
Thus the signed sum with its full dependence on $\tau$ at NLL does not grow in proportion to $\tau$ (Fig.~\ref{fig:signedsum}(b)).

The values~\eqref{eq:values} refer to the energy scale of~\eqref{eq:kin}.
A change in the logarithm of the energy scale adds to $H$ the product of that change and the derivative of the LL function with respect to $\tau$.
This derivative is the same at all eight configurations of~\eqref{eq:projection}, where $w=\pm i$.
Thus the signed sum removes changes in the logarithm that are sums of separate functions of $p_A$ and $p_B$, although other changes can alter the values.
Through NLL the values are unchanged if we multiply the scale by a factor depending only on the momenta at one production vertex.
The logarithm of the scale in~\eqref{eq:kin} is itself such a sum up to a term common to the eight configurations, so a common $s_{45}$ can replace the common rapidity through NLL\@.

We first select the NLL terms at fixed $\tau$ and then increase the rapidity at fixed nonsingular momenta.
The signed sum $\mathfrak BH(\tau)$ approaches a constant times $e^{-E_1(0)\tau}$ at large rapidity.
The constant in~\eqref{eq:limit} is proportional to $S(0)$ of~\eqref{eq:slopevalue}, the value of $S(\nu)$ at the minimum of the LO eigenvalue.
We compute the coefficient of the exponential in the signed sum for five flavors with the energy scale and coupling used here.
It comes within 10 percent of the constant only near $\tau=\TauTenPercentShort$, a rapidity of $\RapidityTenPercent$ at $a=\InputCoupling$ (Appendix~\ref{sec:appkernel}).

In the signed sum~\eqref{eq:projection} the LL term and all planar $\mathcal N=4$ terms through NLL cancel.
We have derived the part~\eqref{eq:reducedimpact} of the NLO impact factor that enters the two lowest orders~\eqref{eq:projected} and computed their values~\eqref{eq:values}.
The terms with $b$ and $d$ give a nonzero sum at two and three loops in planar QCD with five flavors.
The insertion of $\delta K$ between Born impact factors first enters the sum at three loops, beside the terms from the LO evolution with one NLO impact factor.
In the next section we propose a relation between this sum and the discontinuity of the amplitude.

\section{Relation to the discontinuity of the amplitude}
\label{sec:relation}

The rate and the other results of Secs.~\ref{sec:running} to~\ref{sec:projection} concern the two-Reggeon matrix element independently of its relation to the amplitude.
We propose a relation through NLL for the discontinuity of the logarithm of the planar amplitude in the invariant of gluons~4 and 5.
The signed sum~\eqref{eq:projection} of this discontinuity over the eight configurations of the transverse momenta would equal a known factor times the signed sum of the NLL function.
This equality would allow a test of~\eqref{eq:values} at two and three loops using only values of the amplitude in the physical region, given the further inputs below on its energy dependence.

Gluons~3 and 6 are incoming in the Mandelstam region, with $s_{12}>0$ and $s_{45}>0$.
The other seven invariants of two or three consecutive gluons are negative.
These seven invariants and $s_{12}$, taken above its branch cut, have the same values on both sides of the branch cut in $s_{45}$.
Of the two boundary values, the one above both branch cuts is the physical amplitude.
We reach the value below the branch cut in $s_{45}$ in multi-Regge kinematics by continuing the transverse momenta to complex values (Appendix~\ref{sec:apptwoloop}).
It lies outside real Minkowski kinematics since $s_{12}$ and $s_{45}$ are on opposite sides of their cuts.
The difference between the physical amplitude and the value below the branch cut in $s_{45}$ gives the discontinuity in $s_{45}$.
By contrast, the Mandelstam cut is the exchange of two Reggeized gluons, while the unitarity cut in $s_{45}$ is the sum over real intermediate states in this channel.

We divide the ultraviolet-renormalized planar partial amplitude $\mathcal A$ by its tree value $\mathcal A^{\rm tree}$ and take the logarithm.
Factors common to the two boundary values, including the outer trajectories and a common normalization of the production vertices, cancel in the difference of logarithms.
We take the difference $\Delta$ by subtracting the value below the cut in $s_{45}$ from the value above it.
We then extract the finite Laurent coefficient $[\epsilon^0]$ of the difference.
The last operation, denoted by the subscript lead, selects the leading power in the three rapidity gaps at fixed transverse momenta.
For the resulting discontinuity $\mathcal D$ and the NLL function $H$ of~\eqref{eq:matrixelement} we propose
\begin{equation}
\mathfrak B\,\mathcal D=\frac{i\,a^2}{2}\,\mathfrak BH(\tau)\quad\text{through NLL},\qquad \mathcal D=\Big\{[\epsilon^0]\,\Delta\log\frac{\mathcal A}{\mathcal A^{\rm tree}}\Big\}_{\rm lead}\,.
\label{eq:proposal}
\end{equation}
We propose the same relation for a component~\eqref{eq:density} with nonzero unequal conformal spins.

At one configuration $\mathcal D$ also contains terms from the exchange of Regge poles and a part even in $i\pi$, the terms in which the continuation of the energies gives an even number of factors $i\pi$.
Both contributions are absent from the right side of~\eqref{eq:proposal} and both cancel in the signed sum and in a component with nonzero unequal spins.
For planar QCD we assume the five-term Regge-pole form of Eq.~(29) of Ref.~\cite{Lipatov:2010qf}, in which each vertex coefficient depends only on the momenta at its own production vertex.
We assume in addition that the coefficients of the infrared poles in the phases of the two production vertices are independent of the transverse momenta.
The one-loop phases of the two production vertices in planar $\mathcal N=4$ super Yang-Mills theory have finite parts that depend only on the moduli of $p_A$ and $p_B$ and on the common $|q_2|$ (Eqs.~(21) and (28) of Ref.~\cite{Lipatov:2010qf}).
We assume the same dependence for the finite parts of these phases in planar QCD\@.
The configurations have in common the magnitude of the momentum transfer, the renormalization scale, the rapidity and the two outer rapidity gaps, between gluons~3 and 4 and between gluons~5 and 6.
Each term that the logarithm of this form contributes to $\mathcal D$ at leading power through NLL then depends on one ratio alone, on the moduli or on $w$.
Both combinations therefore remove these terms.
We assume that the trajectory and the phases each contain at most one power of $1/\epsilon$ per power of $a$.
The first Regge-pole term that these combinations could keep is then of order $a^4Y^0$.
Adding the Mandelstam cut to the Regge-pole form gives the pole-plus-cut form.
Through NLL each term in the even part of the discontinuity has two factors of $i\pi$ if both boundary values have the pole-plus-cut form.
Only the one-loop phases of the production vertices and LL terms can then contribute to this part.
The part even in $i\pi$ thus depends on $\tau$, and the ratios $p_A$ and $p_B$ enter only through $w$ and their moduli.
The eight configurations have the same moduli, and the weights at each value of $w$ sum to zero.
A function of $w$ and the moduli has equal conformal spins at the two production vertices, so it has no component with unequal spins.
Both combinations therefore remove the even part of the discontinuity.
The three-loop term~\eqref{eq:realpart} in planar $\mathcal N=4$ super Yang-Mills theory is an example.

The unitarity cut in $s_{45}$ gives $\mathcal D_{\rm cut}$ at two loops and leading power from intermediate states of two and three particles (Appendix~\ref{sec:apptwoloop}).
For the signed sum we assume that the difference of the boundary values equals the unitarity cut in $s_{45}$, as stated in~\eqref{eq:bvequality}, but the rate of mixing derived in Sec.~\ref{sec:running} from the evolution kernel does not depend on this assumption.
This assumption excludes a further term from the continuation to the value below the branch cut in $s_{45}$.
We propose that the signed sum of the unitarity cut in $s_{45}$ at this order equals that of $(i/2)\,H(0)$ and verify this equality for quark and scalar loops below.
The notation $[a^2]$ selects the two-loop coefficient.
At this order the proposed relation~\eqref{eq:proposal} consists of the two equalities
\begin{align}
{}[a^2]\,\mathfrak B\,\mathcal D&=[a^2]\,\mathfrak B\,\mathcal D_{\rm cut}\,,\label{eq:bvequality}\\
{}[a^2]\,\mathfrak B\,\mathcal D_{\rm cut}&=\frac i2\,\mathfrak B\,H(0)\,.\label{eq:ncequality}
\end{align}

The one-loop discontinuity in $s_{45}$ fixes the factor $i/2$.
For one configuration the one-loop discontinuity in $s_{45}$ also contains the central gluon trajectory with its infrared pole.
The discontinuity after the subtraction~\eqref{eq:subtraction} of this term equals $(i/2)\,a$ times the LL function at $\tau=0$ with the prescription~\eqref{eq:prescription}.
The factor $i/2$ is checked by the LL terms through three loops~\cite{Bartels:2009vkz,Lipatov:2010ad}.
We also check it in planar $\mathcal N=4$ super Yang-Mills theory at two loops by comparing our calculation with the published terms, including the constant (Appendix~\ref{sec:apptwoloop}, Eq.~\eqref{eq:calibration}).
The terms in these checks contain neither $b$ nor $d$.
The basis for~\eqref{eq:ncequality} is a general representation of the discontinuity in $s_{45}$ through the two-Reggeon matrix element between impact factors.
This representation was derived at next-to-leading accuracy for the amplitude of negative signature in every $t$ channel~\cite{Fadin:2006bj}.
It rests on the multi-Regge form at one loop, which the derivation assumes for more than one emitted gluon (Appendix~\ref{sec:apptwoloop}).
Fadin and Fiore~\cite{Fadin:2015oda} gave its explicit form in planar $\mathcal N=4$ super Yang-Mills theory.
The extension to the planar partial amplitude with the factor $i/2$ in~\eqref{eq:ncequality} is our proposal.

To test~\eqref{eq:ncequality} we compute its left side from the unitarity cut in $s_{45}$ at two loops.
We work at leading power and leading color without using the two-Reggeon matrix element.
This calculation of the unitarity cut in $s_{45}$ thus gives an independent recomputation of the terms with $b$ and $d$ in the NLO impact factor of that matrix element (see Appendix~\ref{sec:apptwoloop} for the inputs shared with Sec.~\ref{sec:projection}).
In $[a^2]\,\mathfrak B\,\mathcal D_{\rm cut}$ we compute the coefficient of $f$ from a quark loop.
From a scalar loop we compute the coefficient of one minimally coupled complex scalar in the adjoint representation.
The calculation uses tree amplitudes and the quark-loop and scalar-loop parts of two one-loop vertices.
These are the Reggeon-Reggeon-gluon vertex of Sec.~\ref{sec:projection} and the vertex of two gluons and one Reggeized gluon (Appendix~\ref{sec:apptwoloop}).

For $n_s$ such scalars we have $b=(11-2f-n_s)/3$ and $d=(1-f+n_s)/3$.
A quark loop lowers both constants, whereas a scalar loop lowers $b$ and raises $d$.
The quark loop and the scalar loop thus give independent combinations of the coefficients of $b$ and $d$ in the two-loop value of the signed sum.
From these combinations we determine the coefficients separately.
In four dimensions we compare the integrands for the quark loop and for the scalar loop in a common helicity convention (Appendix~\ref{sec:apptwoloop}).
For each configuration the integrand of the unitarity cut in $s_{45}$ equals $i/2$ times the integrand of the two-Reggeon matrix element.
The equality holds at every value of the integration variable where both integrands are regular.
It verifies~\eqref{eq:ncequality} for quark and scalar loops.
It also verifies the corresponding equality for these loops in the relation we propose when a component with nonzero unequal spins replaces the signed sum.
The integrals in units of $i\pi a^2$ agree with the contributions of $b$ and $d$ to the two-loop term of~\eqref{eq:values} to the digits printed in Sec.~\ref{sec:projection}.
This agreement tests the evaluation of the integrals.
We use one further input to obtain the part independent of $f$.
In planar $\mathcal N=4$ super Yang-Mills theory we take the signed sum of the unitarity cut in $s_{45}$ to vanish.
There $n_s=3$ and $f=4$, since each of the four adjoint Majorana fermions counts as $f=1$ at leading color.
Fadin and Fiore~\cite{Fadin:2015oda} used unitarity in this theory to obtain the discontinuity in $s_{45}$ for negative signature.
It depends only on $w$ and $Y$ up to terms that the signed sum removes.
The vanishing of the signed sum of the unitarity cut rests on this result and on the extension to the planar partial amplitude that we propose in~\eqref{eq:ncequality}.
The vanishing sum in this theory and the two computed coefficients give the part independent of $f$ in the two-loop term of~\eqref{eq:values}.

The discontinuity involves the value below the branch cut in $s_{45}$.
Yet physical values of the amplitude at the eight configurations suffice to test the signed sum of Sec.~\ref{sec:projection} if we use the proposed relation~\eqref{eq:proposal} and three further inputs.
These inputs are the assumption below on the logarithms of the energies, the multi-Regge form of the real part and unitarity in $s_{34}$ and $s_{56}$.
Consider the planar partial amplitude with gluons~3 and 6 incoming and $s_{12}$ above its cut.
The signed sum of $[\epsilon^0]\log(\mathcal A/\mathcal A^{\rm tree})$ below the cut in $s_{45}$ has no imaginary part at leading power through NLL\@.
Indeed, below the cut in $s_{45}$ each term odd in $i\pi$ depends through NLL on at most one production vertex (Appendix~\ref{sec:apptwoloop}, Eq.~\eqref{eq:onevertex}) and thus cancels in the signed sum of the logarithms.
In Appendix~\ref{sec:apptwoloop} we derive this dependence using an assumption about the full planar partial amplitude, distinct from the assumptions on the Regge-pole terms alone.
We assume that at leading power through NLL the ratio of the amplitude to its tree value is a function of the logarithms of the energies.
The function contains at most one logarithm per power of the coupling and may include products of logarithms of overlapping channels.
Its coefficients at reflected transverse momenta are the complex conjugates of those at the original momenta.
We also use the multi-Regge form of the real part and unitarity in $s_{34}$ and $s_{56}$, both derived for amplitudes of definite signature~\cite{Fadin:2006bj}.
The multi-Regge form of the real part rests on the one-loop form assumed for more than one emitted gluon.
The test depends on applying both results to the planar partial amplitude.
In Appendix~\ref{sec:apptwoloop} we give the reason why the real part has this form for the planar partial amplitude and the two conditions for using unitarity in the outer invariants.
The cancellation in the planar partial amplitude relies on both results in addition to the assumption on the logarithms of the energies.
Because of this cancellation, the values below the cut in $s_{45}$ contribute nothing to the imaginary part of the signed sum of the discontinuity.
Thus we obtain this imaginary part from the signed sum of the logarithms on the physical values alone.
The signed sum of $H$ is real at the angles of~\eqref{eq:projection} (Appendix~\ref{sec:apptwoloop}).
The symbol $\mathcal A$ in the next equation denotes the physical value of the amplitude above the cuts in $s_{12}$ and $s_{45}$.
The imaginary part of the proposed relation~\eqref{eq:proposal} thus gives
\begin{equation}
{\rm Im}\,\mathfrak B\Big\{[\epsilon^0]\log\frac{\mathcal A}{\mathcal A^{\rm tree}}\Big\}_{\rm lead}=\frac{a^2}{2}\,\mathfrak BH(\tau)\quad\text{through NLL}\,.
\label{eq:physical}
\end{equation}

For the left side we take the eight physical values at the configurations~\eqref{eq:projection}.
We use one regularization scheme and renormalize the amplitude in the $\overline{\rm MS}$ scheme.
All configurations have the same $|q_2|$, $\mu$ and $Y$, although a common $s_{45}$ can replace the common rapidity through NLL (Sec.~\ref{sec:projection}).
The configurations also share the two outer rapidity gaps or, alternatively, the two outer invariants $s_{34}$ and $s_{56}$.
For each value we take the logarithm of the ratio to its tree value and extract the finite part.
We keep its leading power, form the signed sum and take the imaginary part.
The right side of~\eqref{eq:physical}, with which we compare this imaginary part, gives the two-loop term of~\eqref{eq:values} in units of $\pi a^2$.
The term independent of $f$ is $\UnitConnGlueShort$ and the coefficient of $f$ is $\UnitConnFlavShort$, with full digits in~\eqref{eq:values}.
The coefficient of $Y$ on the right side in units of $\pi a^3$ is the three-loop coefficient of~\eqref{eq:values}.
A finite remainder after subtraction of infrared poles may need a conversion, which the ancillary files give through two loops.

At two loops the comparison at order $a^2$ tests the NLO impact factors and the equalities~\eqref{eq:bvequality} and~\eqref{eq:ncequality} together.
The insertion of $\delta K$ first enters the signed sum at three loops, at order $a^3Y$, beside impact-factor terms.
The sum includes the kernel element integrated over the continuous quantum numbers and summed over pairs of odd spins.
The component at $\nu_*$ gives the rate alone at this order because the common exponential is one there.
By~\eqref{eq:physical} physical values of the amplitude at eight points suffice for the signed sum.
A component with two nonzero unequal spins requires a continuum of external momenta (Sec.~\ref{sec:growth}).
Consider the logarithm of the amplitude below the branch cut in $s_{45}$.
Equation~\eqref{eq:onevertex} shows that at leading power through NLL each term odd in $i\pi$ depends on at most one production vertex and thus cancels in this component too.
Physical values then suffice for the component and hence for the rate, given the same inputs and the relation we propose for the component.
For this component we take the logarithm of the physical amplitude above both branch cuts and keep the part odd in $i\pi$.
This part changes sign under reflection combined with complex conjugation, so we need physical values at the reflected transverse momenta too.
We take $f=5/3$ and $a=\InputCoupling$ at the scale $|q_2|$.
For the configurations~\eqref{eq:projection} we keep the full dependence on $\tau$ at NLL\@.
The term we computed beyond NLL contains two insertions of $K_1$ between Born impact factors (Appendix~\ref{sec:appkernel}).
We choose a smaller coupling than in Sec.~\ref{sec:running} because the signed sum of this term then stays below $\TabSecondTauTwoRound$ percent of the NLL sum up to $\tau=2$.
At this coupling the rapidities $Y=4$ and $Y=8$ both give values of $\tau$ in this range.
The signed sum now combines the logarithms of the eight amplitudes, each normalized to its own tree value, and by the proposed relation its imaginary part has modulus $a^2|\mathfrak BH|/2$.
We find $\SizeJumpYfourShort$ at $Y=4$ and $\SizeJumpYeightShort$ at $Y=8$.

Two-loop six-gluon amplitudes of QCD for helicities with a nonzero tree amplitude have been published at two physical points~\cite{Liu:2026mcj} and as symbols at maximal weight~\cite{Carrolo:2025agz,Carrolo:2026qpu}, but neither kind of data tests the assumption~\eqref{eq:bvequality}.
The incoming gluons~1 and 2 at the two points are neighbors in the color ordering, whereas gluons~3 and 6, incoming here, are opposite in that ordering.
The terms with $b$ and $d$ that exhaust the signed sum through NLL lie below the maximal weight of the symbols.
We have checked~\eqref{eq:ncequality} for quark and scalar loops, but we have no pure-gluon calculation of the unitarity cut in $s_{45}$ and the check does not test the insertion of $\delta K$, which starts at three loops.
The comparison~\eqref{eq:physical} uses the imaginary part of the signed sum, whereas we have no prediction for its real part at order $a^2Y^0$, which is next-to-next-to-leading logarithmic in the amplitude itself (Sec.~\ref{sec:running}).
We take one discontinuity, in $s_{45}$ at fixed $s_{12}$ (the channels do not overlap).
The accepted multi-Regge form of amplitudes, which we assume for the Regge-pole terms, has no simultaneous discontinuities in overlapping channels and is disputed in Ref.~\cite{Fadin:2025tez}.

The pure Yang-Mills part of the kernel rests on the two published inputs of Sec.~\ref{sec:running} and on the condition that, to first order in $a$, the kernel annihilates the state given there.
We have no independent calculation of this part.
We have not computed the next-to-next-to-leading logarithmic kernel or the two-loop impact factors.
Reversing the helicity of one emitted gluon would replace both the Born impact factor and the NLO impact factor at its production vertex by their complex conjugates, a case we have not evaluated.

In this section we have proposed the relation~\eqref{eq:proposal} for the signed sum.
At two loops we assume~\eqref{eq:bvequality} and have checked~\eqref{eq:ncequality} for quark and scalar loops.
By~\eqref{eq:physical} the comparison needs only values of the amplitude in the physical region.
Only this proposal connects the amplitude to the results of Secs.~\ref{sec:running} to~\ref{sec:projection}, including the rate.
In the Conclusions we discuss what the rate settles for the Mandelstam cut, the status of the assumed two-loop equality and the proposed test of the signed sum.

\section{Conclusions}
\label{sec:conclusions}

We have derived the rate at which conformal spins one and minus one mix in the six-gluon Mandelstam cut of planar QCD\@.
We use multi-Regge kinematics in the Mandelstam region and work to NLL accuracy in the cut.
The running coupling mixes these leading spins because its scale varies with the angle between the transverse momenta of the two Reggeized gluons.
We choose two states with equal LO eigenvalues, one of each spin.
The changes of spin then add up in proportion to the rapidity interval once we divide out the common LO evolution.
The one-loop beta function and LO eigenvalues alone fix the rate.
Because the two spins mix, one eigenvalue per spin no longer suffices to describe the evolution of the exchanged pair when the one-loop beta function is nonzero.

A state $(n,\nu)$ has conformal spin $n$ and continuous quantum number $\nu$.
The LO eigenvalue vanishes for the states $(1,\nu_*)$ and $(-1,-\nu_*)$, where $\nu_*$ is its positive zero for both spins (Eq.~\eqref{eq:slopevalue}).
We take the component~\eqref{eq:density} of the two-Reggeon matrix element between these states.
The coefficient of its three-loop single logarithm therefore gives the rate $S(\nu)$ at $\nu_*$, with no contribution from NLO impact factors.
Extracting this component requires a continuum of external momenta.

To use amplitude values at individual points we computed a signed sum of the two-Reggeon matrix element over eight configurations of the external transverse momenta.
The sum cancels every term of planar $\mathcal N=4$ super Yang-Mills theory through NLL for the energy scale of~\eqref{eq:kin}.
In planar QCD the two-loop term comes from the NLO impact factors alone.
We find that it is the first nonzero term when planar QCD is asymptotically free.
The spin-changing part of the kernel first contributes at three loops, beside impact-factor terms.
The sum includes other odd spins and integrates over both continuous quantum numbers.

We propose to relate this signed sum of the matrix element to the same signed sum of the discontinuity in $s_{45}$ of $\log(\mathcal A/\mathcal A^{\rm tree})$.
Only the finite part at leading power enters.
At two loops we assume that the discontinuity and the unitarity cut in $s_{45}$ give the same signed sum.
It is not known whether this equality holds in planar QCD\@.
Continuation to the value below the branch cut in $s_{45}$ could give the discontinuity a term absent from the unitarity cut.
We verified the two-loop relation~\eqref{eq:ncequality} between the signed sums of the unitarity cut and the matrix element for quark and scalar loops.
The proposed relation~\eqref{eq:proposal} and the inputs of Sec.~\ref{sec:relation} on the amplitude's energy dependence would allow us to test the signed sum using only physical values of the amplitude at the eight configurations.

Beyond leading order one eigenvalue per spin cannot describe the exchanged pair's evolution in planar QCD if the one-loop beta function is nonzero.
One eigenvalue per spin still suffices in planar $\mathcal N=4$ super Yang-Mills theory.
We computed the two-Reggeon matrix element between the production vertices to follow the evolution of the pair in planar QCD to NLL accuracy.
The pair can change from one leading spin to the other anywhere between the vertices.
Since the NLO impact factors act only at the vertices, we obtained the rate of mixing from the adjoint kernel alone.
An NLL formula for the Mandelstam cut needs the spin-changing elements of this kernel when the one-loop beta function is nonzero.
We chose the M\"obius form of the kernel, which gives the same rate as the standard form, and derived these elements~\eqref{eq:element} in closed form for all unequal spins.

\acknowledgments
This research is supported in part by the Council for Higher Education of Israel through the grant ``Support Program of the High Energy Physics''.

\paragraph{Data availability.}
The programs and numerical data that support the findings of this article are openly available in the ancillary files of its arXiv version.

\paragraph{Use of AI tools.}
During the preparation of this work, the authors used GPT-6.3 Astra, GPT-6.2 Sol, Claude Fable 5.2, Claude Opus 5.5 and Claude Opus 5.6 to write symbolic, numerical, and plotting code, to carry out and check parts of the derivations, and to draft and edit the text. After using these tools, the authors reviewed and verified the code, the derivations, the outputs and the text, and take full responsibility for the content of the publication.

\appendix

\section{The NLO kernel and the rate}
\label{sec:appkernel}

We derive the element~\eqref{eq:element} and the rate~\eqref{eq:slope} from the published kernels, determine which similarity transformations preserve the rate and derive the large-rapidity coefficient used in Sec.~\ref{sec:projection}.
We start with the full NLO term $K_1$ of the planar kernel in the M\"obius form.
The first three terms below give the part of~\eqref{eq:kernel} diagonal in $n$ and $\nu$, and the last term is $\delta K$.
The first term $-\widetilde E$ is the NLO term in planar $\mathcal N=4$ super Yang-Mills theory, while the rest give the difference between QCD and that theory.
The operator $\widetilde E$ multiplies the state $(n,\nu)$ by the NLO eigenvalue $\widetilde E_n(\nu)$ of Eq.~(24) of Ref.~\cite{Fadin:2011we}.
In our sign convention the BFKL eigenvalue of planar $\mathcal N=4$ super Yang-Mills theory is $-a\,(E_n+a\,\widetilde E_n)$ in the coupling of dimensional reduction.
Here $\mathcal N$ is another multiplier on the harmonics and $c_\mu$ a constant depending on the flavor content and renormalization scale $\mu$.
We find
\begin{equation}
\begin{aligned}
&K_1=-\widetilde E-\frac12\,c_\mu E+\frac b4\big(\mathcal N-E^2\big)+\delta K,\qquad \mathcal N_n(\nu)=\frac{4n^2}{(n^2+4\nu^2)^2},\\
&c_\mu=\frac{67-10f}{9}-b\log\frac{|q_2|^2}{\mu^2},\qquad (Em)(z)=\log|1+z|^2\,\log\frac{|1+z|^2}{|z|^2}\,.
\end{aligned}
\label{eq:fullkernel}
\end{equation}
The renormalization scale $\mu$, kept general in the appendices, enters only the diagonal term $-\frac12c_\mu E$ and hence does not affect the rate.
The elements of $\delta K$ at equal spins and $\nu\neq\nu'$ enter neither the rate nor the signed sum over the eight configurations of the transverse momenta.
For $b\neq0$ and $\nu\neq0$ they connect $(1,\nu)$ with $(1,-\nu)$ and likewise $(-1,\nu)$ with $(-1,-\nu)$.
Since the two states in each pair have equal LO eigenvalues, the element of $\delta K$ between them gives a term linear in rapidity at fixed spin once we divide out the common LO evolution.
The correction for the color singlet at spin zero mentioned in the Introduction~\cite{Ross:2008ur} is of this kind.

We subtract the real kernel of planar $\mathcal N=4$ super Yang-Mills theory from that of QCD to obtain the terms besides $-\widetilde E$ in~\eqref{eq:fullkernel}.
We take the two real kernels and the coefficient of the beta function from Ref.~\cite{Bartels:2012sw}.
The kernels are given in Eqs.~(18) and (19) of that work and the field contents and coupling in Eqs.~(8) to (10).
The gluon part of this QCD kernel is that of Ref.~\cite{Fadin:2000kx} and the quark part that of Ref.~\cite{Fadin:1998jv}, which also gives the coefficient of $f$.
We use the $\overline{\rm MS}$ coupling for QCD and the coupling of dimensional reduction for planar $\mathcal N=4$ super Yang-Mills theory.
Let $z'$ denote $z$ after one emission and $y=z'/z$ the ratio of its values after and before emission.
We write $m'=m(zy)$ for $m$ after emission and use the measure $d\omega=d^2y/(2\pi|y|^2)$.
In the published kernel the logarithm of the squared emitted momentum divided by $|q_2|^2$ is $\frac12(m+m')$ plus a function of $y$ alone.
We express the real kernel of QCD minus that of planar $\mathcal N=4$ super Yang-Mills theory in terms of the functions $K_0$ and $K_b$ of the real kernel.
At nonzero emission the difference per $a^2\,d\omega/2$ is
\begin{equation}
\begin{aligned}
&\Big(c_\mu-\frac b2\,(m+m')\Big)K_0(y)-b\,K_b(y),\\
&K_0(y)=\frac{1+|y|^2}{|1-y|^2}-1,\qquad K_b(y)=\frac{(1+|y|^2)\log|1-y|^2-|y|^2\log|y|^2}{|1-y|^2}\,.
\end{aligned}
\label{eq:realkernel}
\end{equation}
The LO real kernel $K_0$ acts by $\int d\omega\,K_0(y)\,[g(z)-g(zy)]=(Eg)(z)$.
The same integral with $K_b$ in place of $K_0$ has eigenvalue $-\frac12\big(E_n^2-\mathcal N_n\big)$.
Thus the terms with $c_\mu$ and $K_b$ give the second and third terms of~\eqref{eq:fullkernel}, diagonal in $n$ and $\nu$.
The remaining term weights the LO real kernel by the mean of $m$ before and after emission.
Its action on a state $g$ involves the following integral with $g'=g(zy)$,
\begin{equation}
\begin{aligned}
&\int d\omega\,K_0(y)\,(m+m')\,\big(g-g'\big)=m\,Eg+E(mg)-g\,E(m),\\
&g'=g(zy),\quad m'=m(zy)\,.
\end{aligned}
\label{eq:transfer}
\end{equation}
Indeed, $(m+m')(g-g')$ is the sum of $m(g-g')$ and $mg-m'g'$ minus $g(m-m')$.
Each difference gives one action of the LO operator, with $E(m)$ the function $(Em)$ of~\eqref{eq:kernel} and~\eqref{eq:fullkernel}.
Multiplying the right-hand side by $\frac b4$ gives both nonlocal terms of $\delta K$ and half the local term.
The condition of Sec.~\ref{sec:running} on the state $1-\frac{ab}{4}\,m$ fixes the other half.

In the decomposition $S=S_g+f\,S_f$ the pure Yang-Mills part is $S_g$ and the coefficient of $f$ is $S_f$.
We derive $S_f$ from quark loops alone between the states $(1,\nu)$ and $(-1,-\nu)$ in the planar limit.
The term with $m+m'$ in~\eqref{eq:transfer} gives the integral $I_\nu$ over $\beta$, while the other half of the local term gives the sum $M_\nu$ over $j$.
In terms of LO eigenvalues we find
\begin{equation}
\begin{aligned}
&I_\nu=\int_0^\infty\frac{2r\big[2(1+r^2)\cos(2\nu\beta)-2r-(r+r^3)\cos(4\nu\beta)\big]}{1-r^2}\,d\beta=E_2(2\nu)-2E_1(\nu),\\
&r=e^{-\beta},\\
&M_\nu=\sum_{j\ge1}\frac{4(j+1)}{j(j+2)\big((j+1)^2+4\nu^2\big)}+\frac{2}{1+4\nu^2}-\frac{1-4\nu^2}{(1+4\nu^2)^2}=\frac{2E_2(2\nu)}{1+4\nu^2},\\
&S_f(\nu)=\frac16\Big[\frac{2I_\nu}{1+4\nu^2}+M_\nu\Big]=\frac23\,\frac{E_2(2\nu)-E_1(\nu)}{1+4\nu^2},\\
&0=S_g+4S_f+\frac64\,S_f\ \Longrightarrow\ S_g=-\frac{11}{2}\,S_f.
\end{aligned}
\label{eq:fermionslope}
\end{equation}
The last line follows because the kernel in the M\"obius form conserves conformal spin in planar $\mathcal N=4$ super Yang-Mills theory (Sec.~\ref{sec:running}), so the rate vanishes there.
At $\epsilon=0$ each of the four Majorana fermions counts for one unit of $f$ and each of the six scalars for a quarter of a unit (Eq.~(17) of Ref.~\cite{Bartels:2012sw}).
This counting fixes only the factor $-\frac{11}2$, while the dependence on $\nu$ comes from the quark loop.
Thus $S_g+f\,S_f=\big(f-\frac{11}2\big)S_f$ gives~\eqref{eq:slope} since $b=(11-2f)/3$.

To determine the sign of the rate we apply the duplication formula for $\psi$ in~\eqref{eq:energy} to $E_2(2\nu)$.
We obtain $E_1(\nu)-E_2(2\nu)={\rm Re}\big[\psi(\frac32+i\nu)-\psi(1+i\nu)\big]-2\log2-1/(1+4\nu^2)$.
The difference $\psi(\frac32+i\nu)-\psi(1+i\nu)$ is the integral of $e^{-t-i\nu t}/(1+e^{-t/2})$ over $t>0$.
Since the weight of the oscillating factor is positive, the real part of this difference is largest at $\nu=0$, where it equals $2-2\log2$.
The difference of the two LO eigenvalues in~\eqref{eq:slope} is therefore strictly less than $2-4\log2$ for every real $\nu$.
Thus the rate is negative for $b>0$.

The pure Yang-Mills part $S_g$ rests on the two published inputs of Sec.~\ref{sec:running} and on the condition that, to first order in $a$, the kernel annihilates the state given there.
The first input is the real emission part of the octet kernel~\cite{Fadin:2000kx}, renormalized in the $\overline{\rm MS}$ scheme.
We obtain the part independent of $f$ in the difference of real kernels by subtracting the planar $\mathcal N=4$ kernel in the coupling of dimensional reduction.
The second input relates the standard form $\widehat K$ to the M\"obius form $\widehat K_c$ in planar $\mathcal N=4$ super Yang-Mills theory~\cite{Fadin:2013sta}.
Let $\widehat K^B$ denote the Born kernel and $\widehat K^B_r$ its real-emission part.
The indices $\kappa$ and $\kappa^\prime$ denote two eigenfunctions of the LO kernel with eigenvalues $\omega_\kappa$ and $\omega_{\kappa^\prime}$, respectively.
The double index denotes the matrix element between them.
The relation and its matrix element are
\begin{equation}
\begin{aligned}
&\widehat K-\widehat K_c=\frac14\Big[\widehat K^B,\big[\log\big(|\rho_1|^2|\rho_2|^2\big),\widehat K^B_r\big]\Big],\\
&\big(\widehat K-\widehat K_c\big)_{\kappa\kappa^\prime}=-\frac14\,(\omega_\kappa-\omega_{\kappa^\prime})^2\,\big[\log\big(|\rho_1|^2|\rho_2|^2\big)\big]_{\kappa\kappa^\prime}\,.
\end{aligned}
\label{eq:similarityN4}
\end{equation}
Since the trajectory commutes with the logarithm, each commutator gives one factor of the eigenvalue difference.
The extra element of the standard form is finite between unequal spins and vanishes at equal eigenvalue.
Thus the standard and M\"obius forms of the kernel agree between these states at equal eigenvalue.
This agreement allows us to use the counting in~\eqref{eq:fermionslope} for $S_g$ in the standard form as well.

We now extend~\eqref{eq:slope} and~\eqref{eq:linearlaw} to the component $\mathcal H_{nl}$ of~\eqref{eq:density} for any nonzero unequal spins and $\nu\neq\nu^\prime$.
Let $\Psi_A$ and $\Psi_B$ denote the components at $\tau=0$ of the NLO impact-factor terms at vertices $A$ and $B$, respectively.
Both are functions of $\nu$ and $\nu'$.
Integrating over the insertion position $\tau'$ in the first line of~\eqref{eq:slope}, now with two different exponentials, we find through NLL
\begin{equation}
\mathcal H_{nl}(\nu,\nu';\tau)=e^{-E_n(\nu)\tau}\,\Psi_B+e^{-E_l(\nu')\tau}\,\Psi_A+(\delta K)_{nl}(\nu,\nu')\,\frac{e^{-E_n(\nu)\tau}-e^{-E_l(\nu')\tau}}{E_l(\nu')-E_n(\nu)}\,.
\label{eq:oneinsertion}
\end{equation}
The exponential in each impact-factor term contains the LO eigenvalue of the state selected by the Born impact factor at the other vertex.
At equal eigenvalue the fraction tends to $\tau\,e^{-E_n(\nu)\tau}$.
For $(1,\nu)$ and $(-1,-\nu)$ this gives~\eqref{eq:linearlaw} with constant $\Psi_A+\Psi_B$ and rate $S(\nu)$.
The LO eigenvalues for the leading spins at $\nu_*$ and spin zero at $\nu=0$ both vanish, $E_1(\nu_*)=E_0(0)$.
Spin zero cannot contribute here, however, since both spins of the component are nonzero and the signed sum keeps only odd spins (Sec.~\ref{sec:projection}).

A similarity transformation generated by $U$ changes the kernel and the two impact factors together.
The change of the kernel has the form given for the color singlet in Ref.~\cite{Fadin:2012my}.
In bra and ket notation for the inner product~\eqref{eq:pair} the transformation reads
\begin{equation}
\begin{aligned}
&K_1\to K_1+[U,-E],\qquad \langle\chi_A|\to\langle\chi_A|\,(1-aU),\qquad |\chi_B\rangle\to(1+aU)\,|\chi_B\rangle,\\
&[U,-E]_{nl}(\nu,\nu')=\big(E_n(\nu)-E_l(\nu')\big)\,U_{nl}(\nu,\nu')\,.
\end{aligned}
\label{eq:similarity}
\end{equation}
Integration of the commutator over the insertion position gives $U$ at both ends of the evolution.
The changes of the impact factors cancel these terms and thus preserve~\eqref{eq:matrixelement} through NLL\@.
The factor multiplying the element of $U$ in~\eqref{eq:similarity} is the difference of the LO eigenvalues.
Hence the commutator element vanishes at equal eigenvalue if $U_{nl}(\nu,\nu')$ is regular there~\cite{Fadin:2013sta}, so the rate is unchanged.
Examples are the transformation~\eqref{eq:similarityN4} between the standard and M\"obius forms and a change of scale inside the kernel with $U$ proportional to $m$.
Although this generator is unbounded, its elements between different spins are regular at equal eigenvalue since they are the transforms of the harmonics of $m$ given in Sec.~\ref{sec:running}.
The change of scale inside the kernel with $U$ proportional to $m$ has a counterpart for the color singlet in the similarity transformation of Ref.~\cite{Fadin:2012my}.
The generator of that transformation and its commutator with the LO kernel each contain a term proportional to the one-loop coefficient of the beta function.
A common change of the renormalization scale $\mu$ or the energy scale $s_0$ by a factor independent of the external momenta leaves the coefficient of $\tau$ in the bracket of~\eqref{eq:linearlaw} unchanged for another reason.
It adds terms to $H$ involving the LL function and its derivative in $\tau$, neither of which connects unequal spins.
A factor in $s_0$ depending on the momenta at one production vertex alone adds a term with the common exponential and thus changes only the constant of~\eqref{eq:linearlaw}.
A generator singular at equal eigenvalue can move the mixing into the impact factors.
Smooth cutoffs restrict $\nu$ and $\nu^\prime$ to a neighborhood of the point $\nu=\nu_*$, $\nu^\prime=-\nu_*$.
We choose a bounded generator singular on the line $\nu^\prime=-\nu$, where the two LO eigenvalues are equal.
Its element between the two leading spins is
\begin{equation}
U_{1,-1}=-(\delta K)_{1,-1}\;{\rm PV}\frac{1}{E_1(\nu)-E_{-1}(\nu')}\,.
\label{eq:singular}
\end{equation}
The commutator then cancels $(\delta K)_{1,-1}$ in this neighborhood away from the line $\nu^\prime=-\nu$, so the impact factors account for the mixing there.
The coefficient of $\tau$ in the bracket of~\eqref{eq:linearlaw} is unchanged.
A change of the NLO eigenvalue at fixed conformal spin in planar $\mathcal N=4$ super Yang-Mills theory was proposed in Ref.~\cite{Bondarenko:2015tba} and disputed in Ref.~\cite{Fadin:2015xjk}.
The same change was obtained in Ref.~\cite{Bondarenko:2016tws} by moving NLO terms into the eigenfunctions and the impact factor.

The element~\eqref{eq:singular} compensates the difference of the LO eigenvalues, which vanishes linearly on the line $\nu^\prime=-\nu$ near $\nu_*$.
At the minimum $\nu=0$, however, the eigenvalue grows quadratically with coefficient $D_\star$.
Since~\eqref{eq:linearlaw} excludes this point, we average over a normalized packet $\Theta_\theta=(2\theta)^{-1/2}\mathbf 1_{[-\theta,\theta]}$, where the indicator function selects an interval of half width $\theta$.
The brackets average the element between spins $+1$ and $-1$ over one wave packet in $\nu$ and one in $\nu^\prime$ with the measure of~\eqref{eq:element}.
We take a bounded generator $U$ of norm $\|U\|$ and find
\begin{equation}
\begin{aligned}
&0\le E_1(\nu)-E_1(0)\le D_\star\nu^2,\qquad D_\star=14\zeta(3)-8,\\
&\big|\langle\Theta_\theta,[U,-E]\,\Theta_\theta\rangle\big|\le2D_\star\theta^2\,\|U\|,\qquad \big\langle\Theta_\theta,\,(\delta K)_{1,-1}\,\Theta_\theta\big\rangle=\frac{\theta}{\pi}\,S(0)+o(\theta)\,.
\end{aligned}
\label{eq:threshold}
\end{equation}
The first line holds for every real $\nu$.
Inside the packet the eigenvalue differs from its minimum by at most $D_\star\theta^2$, which gives the commutator bound for every $\theta$.
The smooth element $(\delta K)_{1,-1}$ equals $S(0)$ at $\nu=\nu'=0$, which gives the last equality for $\theta\to0$.
For a narrow packet the average of the commutator is therefore suppressed by at least one power of $\theta$ relative to the average of the kernel element.
Thus no bounded generator with the corresponding changes of the impact factors can remove $S(0)$ for $b\neq0$.

We first select NLL at fixed $\tau$ and then take $\tau\to\infty$ at fixed nonsingular external momenta.
After removal of $e^{-E_1(0)\tau}$ the leading contribution comes from spins $+1$ and $-1$ near $\nu=\nu'=0$, where the insertion gives $S(0)$.
The quadratic dependence in~\eqref{eq:threshold} gives Gaussian integrals in $\nu$ and $\nu^\prime$.
Integrating next over the position $\tau'$ we find at unit moduli and the angles of~\eqref{eq:projection}
\begin{equation}
\lim_{\tau\to\infty}e^{E_1(0)\tau}\,\mathfrak BH(\tau)=\frac{4\pi}{D_\star}\,S(0),\qquad
\int_0^\tau\frac{d\tau'}{2\pi}\,\frac{\pi}{D_\star\sqrt{\tau'(\tau-\tau')}}=\frac{\pi}{2D_\star}\,.
\label{eq:limit}
\end{equation}
The position integral gives $\pi/(2D_\star)$ at every $\tau$, which accounts for the constant coefficient in~\eqref{eq:limit}.
The product of the transforms of the two Born impact factors is $-4$ at $\nu=0$, apart from the phase included in~\eqref{eq:selection}.
By~\eqref{eq:selection} the pairs of conformal spins $(+1,-1)$ and $(-1,+1)$ each enter with the factor $-1$.
The signed sum~\eqref{eq:selection} gives the same limit for other moduli $r_A=|p_A|$ and $r_B=|p_B|$ if we keep the angles of~\eqref{eq:projection}.
The limit~\eqref{eq:limit} is $\LimitNf$ for $f=5/3$ and $\LimitGlue$ for pure Yang-Mills theory.
The next minimum among the odd spins selected by the signed sum lies $E_3(0)-E_1(0)=8/3$ above the lowest one.
The terms with one NLO impact factor in the signed sum~\eqref{eq:projection} fall like $\tau^{-1/2}$ relative to the leading term for $b>0$.
The power follows from counting the integrals.
Each term with one NLO impact factor has one Gaussian integral over $\nu$, whereas the leading term has two Gaussian integrals and an integral over the position of the insertion in~\eqref{eq:limit}.
We computed the coefficient of this power and found it to be nonzero for $b>0$.

We take $f=5/3$ and use the configurations~\eqref{eq:projection}, the energy scale~\eqref{eq:kin} and the M\"obius form of the kernel and impact factors.
Here the coupling is defined in the $\overline{\rm MS}$ scheme at $\mu=|q_2|$ (Sec.~\ref{sec:running}).
The coefficient of $e^{-E_1(0)\tau}$ in $\mathfrak BH(\tau)$ comes within 10 percent of~\eqref{eq:limit} only near $\tau=\TauTenPercentShort$ and still differs by $\DistTwentyFour$ percent at $\tau=24$.
This range depends on scale and scheme beyond NLL since changing $\mu$ changes $a$ and hence $\tau$ at given energy.
Two insertions of $K_1$ between the Born impact factors give one term beyond NLL, of order $a^3$ at fixed $\tau$, whose signed sum we use to gauge the size of such terms.
At $a=\InputCoupling$ we find that its signed sum amounts to $\TabSecondTauOne$ percent of $a^2\,\mathfrak BH(\tau)$ at $\tau=1$, $\TabSecondTauTwo$ percent at $\tau=2$ and $\TabSecondTauEight$ percent at $\tau=8$.
These fractions for this one contribution also depend on scale and scheme.
The limit~\eqref{eq:limit} is a property of the NLL function.
The coefficient of the leading exponential in its signed sum comes close to this limit only where the term with two insertions at this coupling and in this scheme is several times the NLL sum.

\section{NLO impact factors and the values of the signed sum}
\label{sec:appimpact}

We derive the NLO impact factor used in~\eqref{eq:reducedimpact} and give the contributions to~\eqref{eq:projected} and the method of their evaluation.
For each emitted gluon we divide the Reggeon-gluon impact factor $\Phi$ by the Reggeon-Reggeon-gluon vertex $\mathcal C$ through one loop.
The superscripts $(0)$ and $(1)$ denote the Born and one-loop terms, respectively.
We take $\Phi$ and $\mathcal C$ for definite helicities of the two emitted gluons.
Our convention is to contract the transverse vectors of $\Phi$ and $\mathcal C$ so that the combination of components is $x+iy$ for gluon~4 and $x-iy$ for gluon~5.
The momentum transfers $q_2$ and $q_3$ on the two sides of gluon~5 enter its vertex with reversed signs.
The contraction for gluon~5 gives $\chi_p$ in Eq.~\eqref{eq:matrixelement} and $v_p$ in Eqs.~\eqref{eq:ends} and~\eqref{eq:matter}.
Contracting the vectors for gluon~4 gives the complex conjugates of these functions.
For vertex $A$ we use the functions themselves at $p=p_A$ in the first argument of~\eqref{eq:matrixelement}, since the inner product~\eqref{eq:pair} already conjugates this argument.
The opposite choice of contractions for the two gluons gives the complex conjugate of every formula.
The function $I$ of $z/p$ enters the planar $\mathcal N=4$ part of the NLO impact factor in~\eqref{eq:ends}.
It is one eighth of the bracket in Eq.~(36) of Ref.~\cite{Fadin:2014gra} after removal of the terms independent of $z/p$.
In that equation $z$ denotes our $z/p$.
We take the logarithm of $(1-z)/(1-\overline z)$ there to be the difference of logarithms with $-\pi<\arg(1-z)<\pi$.
For general $\mu$ we obtain
\begin{equation}
\begin{aligned}
\chi_p&=\frac{\Phi^{(0)}}{\mathcal C^{(0)}},\qquad \chi_{1,p}=\frac{\Phi^{(1)}}{\mathcal C^{(0)}}-\chi_p\,\frac{\mathcal C^{(1)}}{\mathcal C^{(0)}},\qquad v_p=b\,v^{(b)}_p+d\,v^{(d)}_p,\qquad d=\frac{1-f}{3},\\
\chi_{1,p}&=\frac12\,\chi_p\big[I(z/p)-\zeta(2)\big]+\frac14\Big[(c_\mu-bm)\,\chi_p+v_p\Big]\,.
\end{aligned}
\label{eq:ends}
\end{equation}
In planar $\mathcal N=4$ super Yang-Mills theory the constant $-\zeta(2)$ is the impact-factor constant minus the vertex constant (Eqs.~(4.11) and (4.12) of Ref.~\cite{Fadin:2015oda}).
The planar $\mathcal N=4$ part with $I$ and the term with $c_\mu$ depend on $z/p$ alone and thus make up the part set aside in~\eqref{eq:reducedimpact}.
We follow Eqs.~(3.17), (5.22), (5.24) and (5.25) of Ref.~\cite{Fadin:2015zea} for $v_p$.
The function $R_k$ in the notation of that work enters its Eq.~(5.24).
We use the full expression in Eq.~(5.22) in place of the expansion in Eq.~(5.23) of the arXiv version.

We derive the factor $1-\chi_p$ common to all terms of $v_p$ using momenta in units of $q_2$.
The emitted gluon has momentum $\hat k$, equal to $k_1$ at vertex $A$ and $-k_2$ at vertex $B$.
In these units $\rho_1$ is denoted by $\hat y$.
The substitution $\rho_1=q_2z/(1+z)$ gives both the measure $d^2z/|z|^2$ for the two momenta and $\hat y$ in~\eqref{eq:matter}.
The outer Reggeized gluon of momentum $q_1$ or $q_3$ has $\hat q=\hat k+1$ at the external momenta.
At the internal momenta, those of the loop, $\hat q'=\hat k+\hat y$ takes its place.
The terms $T_{\rm loc}$ with $b$ and $d$ in the one-loop correction to the Reggeon-Reggeon-gluon vertex occur at both the external and the internal momenta.
In each case the arguments are the momenta of the Reggeized gluon on either side of the emission.
Up to a constant factor the function $\mathcal U(Q)=1/Q-1/\hat k$ is the helicity component of the Born vertex in Eq.~(3.16) of Ref.~\cite{Fadin:2015zea} divided by $|Q|^2$.
Here $Q$ denotes the momentum $q_1$ of that equation.
The term at the internal momenta enters with the factor $\mathcal U(\hat q')/\mathcal U(\hat q)=1-\chi_p$, so that
\begin{equation}
T_{\rm loc}(\hat q,1)-\frac{\mathcal U(\hat q')}{\mathcal U(\hat q)}\,T_{\rm loc}(\hat q',\hat y)-\chi_p\,T_{\rm loc}(\hat q,1)=(1-\chi_p)\big[T_{\rm loc}(\hat q,1)-T_{\rm loc}(\hat q',\hat y)\big]\,.
\label{eq:weight}
\end{equation}
The last term on the left comes from division by the vertex in~\eqref{eq:ends}.

The coefficients $b$ and $d$ multiply tensors in the one-loop Reggeon-Reggeon-gluon vertex~\cite{Fadin:2015zea}.
We contract these tensors according to our helicity convention for gluon~5 and obtain $v^{(b)}_p$ and $v^{(d)}_p$ of~\eqref{eq:ends}.
Here the argument $y$ is 1 at the external momenta and $\hat y$ at the internal momenta.
We find
\begin{equation}
\begin{aligned}
&\hat k=\frac{1}{1+p}-1,\qquad \hat y=\frac{z}{1+z},\\
&X_y=|\hat k+y|^2,\qquad W_y=|y|^2,\qquad Z_y=(\hat k+y)\,\overline y,\qquad \delta_y=X_y-W_y,\\
&\mathcal L_0(y)=\frac{1}{\delta_y}\log\frac{X_y}{W_y},\qquad \mathcal L_2(y)=\frac{1}{\delta_y^3}\Big[\frac{\delta_y(X_y+W_y)}{2X_yW_y}-\log\frac{X_y}{W_y}\Big],\\
&P^{(b)}(y)=-2\hat k\,\overline y\,\mathcal L_0(y),\qquad T^{(d)}(y)=|\hat k|^2Z_y\Big[2\big(X_y+W_y-2Z_y\big)\mathcal L_2(y)-\frac{1}{X_yW_y}\Big],\\
&\big(v^{(b)}_p,v^{(d)}_p\big)=(1-\chi_p)\Big\{\big(P^{(b)},T^{(d)}\big)(1)-\big(P^{(b)},T^{(d)}\big)(\hat y)\Big\}\,.
\end{aligned}
\label{eq:matter}
\end{equation}
The last line gives the difference~\eqref{eq:weight} with its factor $1-\chi_p$.
The function $P^{(b)}$ gives the terms with $b$ after removal of $-b\,m\,\chi_p$ and the tensor term $T^{(d)}$ gives those with $d$.
At $X_y=W_y$ the limits are $\mathcal L_0=1/W_y$ and $\mathcal L_2=1/(6W_y^3)$.

The spin-zero part of~\eqref{eq:matrixelement} needs a prescription because the integral over $z$ is singular at $z\to0$.
We write $t=\log|z|^2$ and abbreviate the integral by $[g]=\int d^2z\,g/|z|^2$.
The moments of the Born impact factors are $F_j=\langle\chi_A,E^j\chi_B\rangle$ for $j\ge1$ and $F_{\mathcal N}=\langle\chi_A,\mathcal N\chi_B\rangle$.
Let $v_A$ and $v_B$ be the values of $v_p$ at the two vertices.
The coefficient of $a$ in~\eqref{eq:matrixelement} is the LL function $F$.
For this function and the NLL function $H$ we obtain
\begin{equation}
\begin{aligned}
F(\tau)&=F_0+\big\langle\chi_A,(e^{-\tau E}-1)\chi_B\big\rangle,\qquad F_0=-2\pi\log\frac{|1+w|^2}{|w|},\\
H(\tau)&=C^h_{20}+\big\langle\chi_{1,A},(e^{-\tau E}-1)\chi_B\big\rangle+\big\langle\chi_A,(e^{-\tau E}-1)\chi_{1,B}\big\rangle\\
&\quad+\int_0^\tau d\tau'\,\big\langle\chi_A,e^{-(\tau-\tau')E}K_1e^{-\tau'E}\chi_B\big\rangle,\\
C^h_{20}&=-\frac12F_2-\frac32F_{\mathcal N}+\Big(\frac12c_\mu-\zeta(2)\Big)F_0-b\Big(\big[m\,\overline{\chi_A}\chi_B-t\,\mathbf 1_{t<0}\big]-\frac\pi2\log^2|p_Ap_B|\Big)\\
&\quad+\frac12\big[\overline{v_A}\chi_B+\overline{\chi_A}v_B\big]\,.
\end{aligned}
\label{eq:prescription}
\end{equation}
To define $F_0$ at $\tau=0$ we subtract $1/|z|^2$ from the integrand inside the disk $|z|^2<|p_Ap_B|$ and integrate over the whole plane.
The subtraction for the term with $m$ has an extra factor $t$.
Here we use the disk $t<0$, and the term in $\log^2|p_Ap_B|$ accounts for the difference between the disks.
The superscript in $C^h_{20}=H(0)$ marks this prescription.
The signed sum over the eight configurations of the transverse momenta, taken under the integral, removes the subtraction and every function of $w$.

Let $\mathfrak B_\gamma$ denote the signed sum over $j$ and $\eta$ at fixed moduli $r_A$ and $r_B$.
The index $j$ counts how many times we shift both $\phi_A$ and $\phi_B$ by 90 degrees.
The sign $\eta=\pm1$ selects the value of $\phi_B$ 90 degrees above or below $\phi_A$.
We denote the value of $\phi_A$ at $j=0$ by $\gamma$.
For spin $n$ in $\phi_A$ and spin $l$ in $\phi_B$ we have
\begin{equation}
\begin{aligned}
\mathfrak B_\gamma C&=\frac18\sum_{j=0}^{3}\sum_{\eta=\pm1}\eta\,(-1)^j\,C\big(p_A=r_A\,e^{i\gamma}i^{\,j},\ p_B=r_B\,e^{i\gamma}i^{\,j+\eta}\big),\\
\mathfrak B_\gamma\big[e^{in\phi_A-il\phi_B}\big]&=-i\sin\frac{l\pi}{2}\;e^{i(n-l)\gamma}\;\mathbf 1_{\,n-l\equiv2\ ({\rm mod}\ 4)}\,.
\end{aligned}
\label{eq:selection}
\end{equation}
The factor $(-1)^j$ in~\eqref{eq:selection}, which changes sign at each shift, imposes $n-l\equiv2$ modulo 4.
The two values of $\phi_B$ give $-i\sin(l\pi/2)$, which excludes even spins, and the value $\gamma$ gives $e^{i(n-l)\gamma}$.
We recover~\eqref{eq:projection} at $r_A=r_B=1$ and $\gamma=\pi/4$, where each of the pairs of conformal spins $(+1,-1)$ and $(-1,+1)$ enters with the factor $-1$.

The first line of~\eqref{eq:projected} gives the two-loop value under the conditions of~\eqref{eq:values}.
Only $v_p$ and the term with $m$ contribute to the signed sum.
We use the constants $\lambda$ and $R$ defined in the second line below and denote Catalan's constant by $G$.
The two vertices contribute $-\frac b4\,m\,\chi_p$ each, giving $-\frac b2\,\mathfrak B\langle\chi_A,m\,\chi_B\rangle$ in all.
We derive the first term below by evaluating this matrix element in closed form.
The second and third terms come from $v^{(b)}_p$ and $v^{(d)}_p$, respectively, each paired with the Born impact factor at the other vertex.
We evaluate the right side of~\eqref{eq:ncequality} numerically by quadrature of the first line of~\eqref{eq:projected}, using the method given at the end of this appendix.
The quark-loop and scalar-loop integrals of the unitarity cut in $s_{45}$ give the coefficients of $b$ and $d$ on the left side in closed form (Appendix~\ref{sec:apptwoloop}).
The equality of the integrands in Appendix~\ref{sec:apptwoloop} verifies~\eqref{eq:ncequality} for quark and scalar loops (Sec.~\ref{sec:relation}).
The agreement of the two sides, one evaluated by quadrature and the other in closed form, tests the evaluation of the integrals.
Dividing the two coefficients by $i/2$ gives those of $b$ and $d$ in $\mathfrak BH(0)$.
The part proportional to $b$ is the sum of the first and second terms, so subtracting the first term gives the closed form of the second term.
The part proportional to $d$ is the third term, so that the two-loop value is
\begin{equation}
\begin{aligned}
\mathfrak BH(0)&=-\pi\lambda^2\,b-\pi\Big[\frac{\sqrt2}{4}\,R-G\Big]\,b+\pi\Big[4\sqrt2\,\lambda+\frac{\log2}{2}-1-\frac{\sqrt2}{2}\,R-G\Big]\,d,\\
\lambda&=\log\big(1+\sqrt2\big),\qquad R=\lambda^2+\frac{\pi^2}{3}+{\rm Li}_2\big(3-2\sqrt2\big)\,.
\end{aligned}
\label{eq:parts}
\end{equation}
Combining the first two terms to obtain the coefficient of $b$, we find $\UnitCtwoB\,b+\UnitDPartShort\,d$ at two loops.
At three loops we compute the coefficient of $\tau$ by quadrature and find $\UnitCthreeB\,b\UnitCthreeD\,d$.
After division by $2\pi$ these two sums give the two-loop term and the three-loop coefficient of~\eqref{eq:values} in Sec.~\ref{sec:projection}, each split into parts proportional to $b$ and $d$.
Since $b$ and $d$ are linear in $f$, each split determines the term independent of $f$ and the coefficient of $f$ in~\eqref{eq:values}.

We use the energy scale $s_0$ of~\eqref{eq:kin}.
The choice $|k_1||k_2|$ of Ref.~\cite{Fadin:2015oda} leaves the values unchanged because $s_0/(|k_1||k_2|)=1/(|1+p_A||1+p_B|)$ is a product of one factor from each production vertex.
The QCD inputs use dimensional regularization in $D=4+2\epsilon$ and the planar $\mathcal N=4$ inputs use dimensional reduction.
The coupling of dimensional reduction and the $\overline{\rm MS}$ coupling obey $a_{\rm DR}=a+a^2/6$ through second order~\cite{Bartels:2012sw}.
The values~\eqref{eq:values} are unchanged in dimensional reduction if we use the same scheme for the amplitude, since the change in $H$ is a function of $w$ and $\tau$ that the signed sum removes.
The kernel and both impact factors in Sec.~\ref{sec:growth} are in the M\"obius form.
We use the equations of the bootstrap scheme~\cite{Fadin:2015zea} for the terms with $b$ and $d$ in~\eqref{eq:ends} because these terms agree in the bootstrap and M\"obius schemes for matched couplings.
We define the M\"obius form of the QCD kernel and impact factors by applying to them the transformation~\eqref{eq:similarityN4}.
It consists of Born kernels and a logarithm of momenta.
Each change of the NLO impact factor between the bootstrap scheme, the standard scheme and the M\"obius scheme involves only the Born impact factor, Born kernels and logarithms of momenta.
None of these contains $b$ or $d$.
The terms with $b$ and $d$ in the NLO impact factor and their contribution to the signed sum are therefore the same in all three schemes once we match the couplings.
The coefficient of the double pole of the one-loop Reggeon-gluon impact factor, however, depends on the scheme.
In planar $\mathcal N=4$ super Yang-Mills theory the coefficient in the bootstrap scheme is twice the value in the standard and M\"obius schemes~\cite{Fadin:2014gra}.

In the color decomposition of Fadin and Fiore~\cite{Fadin:2015oda} we consider the structure $T^{G_1}T^{G_2}+D^{G_1}D^{G_2}$.
Here $G_1$ and $G_2$ are the two emitted gluons, and $T$ and $D$ are the matrices of the antisymmetric and symmetric structure constants, respectively.
In the planar limit this structure is proportional to the sum of the color trace in the planar order and its reverse.
Fadin and Fiore~\cite{Fadin:2015oda} considered the amplitude of negative signature in planar $\mathcal N=4$ super Yang-Mills theory and calculated its discontinuity in $s_{45}$.
We divide the coefficient of this color structure in that discontinuity by its coefficient in the tree amplitude.
At one loop the ratio for negative signature is half the discontinuity of the planar partial amplitude divided by its tree value.
For this ratio the factor in~\eqref{eq:proposal} is therefore $i/4$ in place of $i/2$.

We use the planar limit, the configurations~\eqref{eq:projection} and the energy scale~\eqref{eq:kin}.
At $\tau=0$ we take the signed sum under the integrals over the $z$ plane in~\eqref{eq:projected}.
The first line gives the two-loop value and the second line the coefficient of $\tau$ at three loops.
We use Gauss-Legendre quadrature on triangles with Duffy variables at the singular points, up to order 60 at both two and three loops.
A radial contour rule gives a second evaluation of the same integrals for the terms with $m$, $v^{(b)}_p$ and $v^{(d)}_p$ at two and three loops.
At three loops we add the insertion of $\delta K$ to the LO evolution of the two impact-factor terms $-\frac b4\,m\,\chi_p$.
This sum equals $\log2$ times the two-loop term with $m$.
The contour rule uses this identity to obtain the sum, while the Gauss rule tests it by evaluating both sides.
For the other integrals the contour rule takes residues in the angle at fixed $|1-p/z|$, where $p$ is the momentum ratio at one production vertex.
We integrate over this modulus by adaptive radial quadrature with absolute tolerance $10^{-13}$.
At finite $\tau$ we multiply the transforms of the two impact factors by the LO evolution and for the kernel term also by~\eqref{eq:element}.
A damping factor in $n$ and $\nu$ multiplies the product before we sum over spins and integrate over $\nu$.
Since the LO evolution is diagonal, a term with one NLO impact factor requires one sum over spin and one integral over $\nu$, while the kernel term requires two sums and integrals over $\nu$ and $\nu^\prime$.
The two evaluations of these sums differ in the damping and the integration step in $\nu$.
Both rules and the sums use double precision.
The independent evaluations agree in all digits printed.
We compare the last two orders of the Gauss rule and obtain~\eqref{eq:values} by both rules and by these sums.
The closed form of the matrix element with $m$, the first term of~\eqref{eq:parts}, checks the two-loop quadrature.
The points of Fig.~\ref{fig:signedsum}(b) are evaluated at both settings of the sums.
A fit of the computed function for $\tau$ from 48 to 512 confirms the closed form~\eqref{eq:limit}.

\section{The discontinuity at two loops}
\label{sec:apptwoloop}

We define the two boundary values in~\eqref{eq:proposal} and the unitarity cut in $s_{45}$ in~\eqref{eq:bvequality}, check the factor $i/2$ at two loops in planar $\mathcal N=4$ super Yang-Mills theory and give the integrand and method of the recomputation.
At the end of this appendix we show why physical values suffice for the comparison in Sec.~\ref{sec:relation}.
Both boundary values have $s_{12}$ above its branch cut.
To reach the value below the branch cut in $s_{45}$ we start with all nine consecutive invariants negative, denoting those of three gluons by $s_{ijk}$.
The seven invariants other than $s_{12}$ and $s_{45}$ keep their final values while the phase of $-s_{45}$ runs from 0 to $+\pi$ at fixed $|s_{45}|$.
The four-dimensional Gram relation determines $s_{12}$ through a quadratic equation.
We take the solution continuous from its physical value at the end point.
The first line defines the cross ratios, and the second line gives the invariants $s_{345}$, $s_{123}$ and $s_{12}$ at leading power in multi-Regge kinematics,
\begin{equation}
\begin{aligned}
&u_1=\frac{s_{12}\,s_{45}}{s_{123}\,s_{345}},\qquad u_2=\frac{s_{23}\,s_{56}}{s_{123}\,s_{234}},\qquad u_3=\frac{s_{34}\,s_{61}}{s_{234}\,s_{345}},\\[5pt]
&s_{345}\simeq\frac{s_{34}\,s_{45}}{|k_1|^2},\qquad s_{123}\simeq\frac{s_{45}\,s_{56}}{|k_2|^2},\qquad s_{12}\simeq\frac{s_{34}\,s_{45}\,s_{56}}{|k_1|^2\,|k_2|^2}\,.
\end{aligned}
\label{eq:crossratios}
\end{equation}
At the end point $\sqrt{(1-u_1-u_2-u_3)^2-4u_1u_2u_3}\simeq u_2(w-\overline w)$ fixes the sign of the square root for $w$ off the real axis.
The second line of~\eqref{eq:crossratios} gives $s_{12}s_{45}=s_{123}s_{345}$ at leading power.
Thus $|u_1-1|\ll1$ throughout the path to the value below the cut in $s_{45}$, and $u_1$ has no net winding.
The cross ratio $u_1$, however, winds once around zero on continuation to the physical value, $u_1\to e^{-2\pi i}|u_1|$~\cite{Lipatov:2010ad}.
The Mandelstam region has the signs of Sec.~\ref{sec:relation} and $s_{123}s_{345}>s_{12}s_{45}$.
The definitions through invariants in Refs.~\cite{Lipatov:2010ad,Fadin:2011we} interchange labels 2 and 3.
The ratio labeled 2 is $u_3$ of~\eqref{eq:crossratios} and the ratio labeled 3 is $u_2$.

For one configuration we use the subtracted discontinuity $\mathcal D_{\rm sub}$.
The signed sum over the eight configurations of the transverse momenta removes the subtraction.
We write $T_1$ and $T_2$ for the one-loop and two-loop terms and $x$ for the logarithm of the trajectory scale relative to $\mu^2$.
Denoting the constant of the two-loop cusp anomalous dimension by $K_c$, we define
\begin{equation}
\begin{aligned}
&\mathcal D_{\rm sub}=\Big\{[\epsilon^0]\Big(\Delta\log\frac{\mathcal A}{\mathcal A^{\rm tree}}-i\pi\big(aT_1+a^2T_2\big)\Big)\Big\}_{\rm lead},\\
&T_1=\frac1\epsilon+x,\qquad x=\log\frac{|q_2|^2|p_Ap_B|}{\mu^2},\\
&T_2=\frac14\Big[\frac{b}{\epsilon^2}+\frac{K_c}{\epsilon}+2K_cx-bx^2-\frac{404-56f}{27}+2\zeta(3)\Big],\\
&K_c=\frac{67-10f}{9}-2\zeta(2)\,.
\end{aligned}
\label{eq:subtraction}
\end{equation}
The subtracted term $i\pi(aT_1+a^2T_2)$ is $-i\pi$ times the gluon trajectory at $|q_2|^2|p_Ap_B|$ through two loops~\cite{Bartels:2012sw}.
We use $D=4+2\epsilon$ throughout and the same regularization scheme for $T_2$ and the amplitude.
The main text uses $\mu=|q_2|$, for which $x=\log|p_Ap_B|$.

We check the normalization for one configuration in planar $\mathcal N=4$ super Yang-Mills theory, subtracting the trajectory of that theory in $\mathcal D^{(4)}_{\rm sub}$.
The Bern-Dixon-Smirnov ansatz~\cite{Bern:2005iz} times the remainder function gives the amplitude divided by its tree value.
We evaluate the two-loop function of the ansatz for any number of legs at $-\epsilon$ since its convention is $D=4-2\epsilon$.
The physical value involves the known remainder function after one winding of $u_1$~\cite{Lipatov:2010qg,Lipatov:2010ad,Fadin:2011we}.
Dual conformal symmetry, the first-entry condition and the Euclidean multi-Regge limit give a remainder function equal to one below the branch cut in $s_{45}$ since $u_1$ stays close to one along the entire path.
Fadin and Lipatov~\cite{Fadin:2011we} use the $w$ of~\eqref{eq:kin} and the same definition $N_c\alpha_s/(2\pi)$ of the coupling.
The energy variable in their dispersion relation, Eq.~(33) of Ref.~\cite{Fadin:2011we}, has logarithm $Y$ at leading power.
Their second variable is $-\log(1-u_1)=Y-\log(|1+w|^2/|w|)$ at leading power.
We identify the coupling in~\eqref{eq:calibration} and~\eqref{eq:realpart} by comparing the constants of the NLO kernels.
There $a$ denotes the coupling of dimensional reduction, $a_{\rm DR}=a+a^2/6$ (Appendix~\ref{sec:appimpact}), with the $\overline{\rm MS}$ coupling $a$ of Sec.~\ref{sec:running} on the right.
The LL terms $-F_1\tau$~\cite{Bartels:2009vkz} and $\frac12F_2\tau^2$~\cite{Lipatov:2010ad} involve the moments of Appendix~\ref{sec:appimpact}.
We write $t_w=\log|w|^2$ and $A_w=\log|1+w|^2$.
We take $\check w=w$ for $|w|\le1$ and $\check w=1/w$ for $|w|>1$.
At leading power the result is
\begin{equation}
\begin{aligned}
&\mathcal D^{(4)}_{\rm sub}=\frac i2\Big\{aF_0+a^2\Bigl[-YF_1-\frac12F_2-\frac32F_{\mathcal N}-\zeta(2)F_0\Bigr]\Big\}+O(a^3),\\
&F_1=\pi A_w\big(A_w-t_w\big),\\
&F_2=\pi\Big(t_wA_w^2-\frac23A_w^3-\frac14t_w^2A_w+t_w\,{\rm Re\,Li}_2(-w)-2\,{\rm Re\,Li}_3(-w)\Big),\\
&F_{\mathcal N}=2\pi\,{\rm Re}\Big[3\,{\rm Li}_3(-\check w)+\frac32\,|t_w|\,{\rm Li}_2(-\check w)+\frac14\,t_w^2\,{\rm Li}_1(-\check w)\Big]\,.
\end{aligned}
\label{eq:calibration}
\end{equation}
Through order $a^2$ the subtracted discontinuity in planar $\mathcal N=4$ super Yang-Mills theory is $i/2$ times the two-Reggeon matrix element of that theory.
This check contains no term with $b$ or $d$.

The part of the discontinuity even in $i\pi$ starts at three loops in planar $\mathcal N=4$ super Yang-Mills theory, and through NLL the signed sum removes it.
The continued planar $\mathcal N=4$ factor $Z$ is the remainder function after the winding of $u_1$ times the phase left by the ansatz after the trajectory subtraction.
Thus $\log Z$ is the subtracted discontinuity $\mathcal D^{(4)}_{\rm sub}$ at leading power through NLL, and~\eqref{eq:calibration} and~\eqref{eq:realpart} expand the same quantity.
The factor $Z$ is the Regge-pole term $\cos(\pi a\,t_w/2)$ plus the Mandelstam cut at $Y-i\pi$~\cite{Lipatov:2010qf,Lipatov:2010ad}, with the NLO terms of Ref.~\cite{Fadin:2011we}.
Let $H^{(4)}$ denote $H$ in this theory and $\Sigma$ the part even in $i\pi$.
Expanding at fixed $\tau$ with $F'$ the derivative of $F$ in~\eqref{eq:prescription} gives
\begin{equation}
\begin{aligned}
&\log Z=\frac{ia}{2}\,F(\tau)+a^2\Big[\frac i2\,H^{(4)}(\tau)+\Sigma(\tau,w)\Big]+O_\tau(a^3),\\
&\Sigma(\tau,w)=\frac\pi2\,F'(\tau)+\frac18\Big(F(\tau)^2-\pi^2t_w^2\Big)\,.
\end{aligned}
\label{eq:realpart}
\end{equation}
Since $\Sigma=0$ at $\tau=0$, this part starts at three loops.
In~\eqref{eq:realpart} the part of $\log Z$ even in $i\pi$ is $a^2\Sigma$.
Its coefficient of $a^3Y$ is therefore the coefficient of $\tau$ in $\Sigma$.
At $w=i$ we find $\NfourRealExact$ for this coefficient, in agreement with the three-loop term of Lipatov and Prygarin~\cite{Lipatov:2010ad} and Ref.~\cite{Fadin:2011we}.
The matrix element alone would miss this term for one configuration.
The signed sum removes $\Sigma$ since it depends only on $w$ and $\tau$.
At the angles of~\eqref{eq:projection} the signed sum of $H$ is real.
The signed sum of the difference between the two boundary values is therefore purely imaginary through NLL if both have the pole-plus-cut form.

\begin{figure}[t]
\centering
\includegraphics[width=\textwidth]{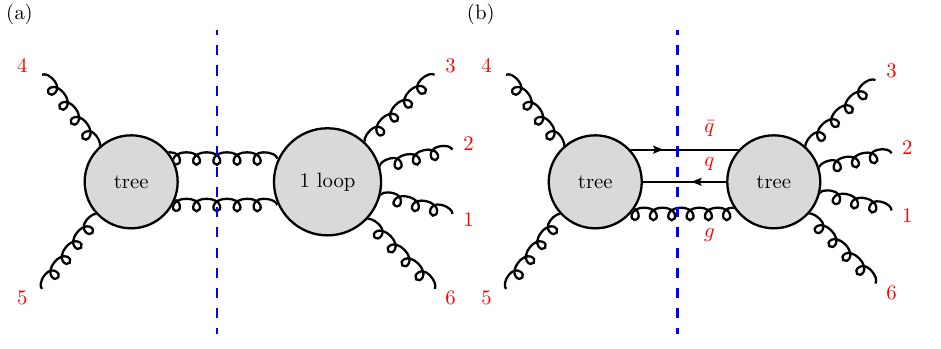}
\caption{%
The intermediate states shown contribute to the coefficient of $f$ in the unitarity cut in $s_{45}$ at two loops and leading power in the planar limit.
The dashed line marks the unitarity cut in this channel and separates gluons~4 and 5 from gluons~3, 2, 1 and 6.
Panel (a) shows two gluons between a tree amplitude and an amplitude with a quark loop.
The loop is on the side of gluons~3, 2, 1 and 6, but both placements contribute.
Panel (b) shows a quark pair and a gluon between two tree amplitudes.
The gluon is next to gluon~5 here.
The mirror order with the gluon next to gluon~4 has equal weight.
}
\label{fig:normalcut}
\end{figure}

We define $\mathcal D_{\rm cut}$ by summing real intermediate states in the $s_{45}$ channel at two loops and leading power, keeping $s_{12}$ fixed above its cut.
Two gluons give a tree times a one-loop amplitude with the loop on either side.
Three particles give a product of trees, with a quark pair for the coefficient of $f$ (Fig.~\ref{fig:normalcut}).
For exchanged momentum $\rho$, called $\rho_1$ in Sec.~\ref{sec:running}, we use $z'=\rho/(q_2-\rho)$ and measure factor $\Upsilon_\epsilon$, equal to one at $\epsilon=0$.
At the production vertex $A$, $\delta v_A$ denotes the change in the quark-loop part of the one-loop Reggeon-Reggeon-gluon vertex, normalized to its tree value, when $q_2$ is replaced by $q_2-\rho$.
The one-loop gluon impact factor is the one-loop vertex of two gluons and one Reggeized gluon, whereas the NLO impact factor of Appendix~\ref{sec:appimpact} couples a Reggeon and a gluon to the two-Reggeon state.
The quark-loop part $c^{(f)}_g$ of the one-loop gluon impact factor includes coupling renormalization.
Its helicity-flip term $\mathcal F_A$ comes from the second tensor term in Eq.~(3.10) of Ref.~\cite{Fadin:2015zea} and has modulus $1/6$ at $\epsilon=0$.
To obtain $\mathcal Q_A$ we divide the contribution of the quark pair replacing one cut gluon by the Born term of that gluon.
A function with the index $B$ is the same function evaluated at $p_B$ for the production vertex $B$.
The overline conjugates only the momenta.
Before taking the signed sum we obtain at leading color the coefficient $[a^2f]$ of $a^2f$ for the unitarity cut in $s_{45}$, denoted by the subscript cut,
\begin{equation}
\begin{aligned}
&[a^2f]\,\Big\{\Delta\log\frac{\mathcal A}{\mathcal A^{\rm tree}}\Big\}_{\rm lead}\Big|_{\rm cut}=i\int\frac{d^{2+2\epsilon}z'}{|z'|^2}\,\Upsilon_\epsilon(z')\,\chi_A(z')\,\overline{\chi_B(z')}\\
&\qquad\times\Big\{\delta v_A+\overline{\delta v_B}+2c^{(f)}_g(|\rho|^2)+\mathcal F_A+\overline{\mathcal F_B}+\mathcal Q_A+\overline{\mathcal Q_B}\Big\}\,.
\end{aligned}
\label{eq:normalcutf1}
\end{equation}
The braces give corrections in units of $a f$ relative to the Born integrand.
At each $z'$ the poles from $2c^{(f)}_g$, $\mathcal Q_A$ and $\overline{\mathcal Q_B}$ cancel, $-\frac23+\frac13+\frac13=0$.
Our helicity convention here is conjugate to the one stated in Appendix~\ref{sec:appimpact} and used in Secs.~\ref{sec:running} to~\ref{sec:relation}.
The comparison with~\eqref{eq:ncequality} is unchanged since the signed sum of $H(0)$ is real at the angles of~\eqref{eq:projection}.
The average over $D-2$ transverse directions at $z'=0$ adds $-i\pi/6$ per $a^2f$ to every configuration.
This term cancels in the signed sum.
The ancillary files give the quark-loop part of the one-loop Reggeon-Reggeon-gluon vertex and the finite part of $\mathcal Q_A$ in closed form.
The scalar functions given there have the same form with different coefficients.

We compute the trees by recursion with off-shell currents.
We use the quark-loop parts of the one-loop Reggeon-Reggeon-gluon vertex and the one-loop gluon impact factor in the form given in Ref.~\cite{Abreu:2024xoh}.
The quark-loop part of the one-loop Reggeon-Reggeon-gluon vertex agrees with Ref.~\cite{Fadin:1998jv} in any dimension and with Ref.~\cite{Fadin:2015zea} for $\epsilon\to0$.
The quark-loop part of the one-loop gluon impact factor also agrees with Ref.~\cite{Fadin:2015zea}.
We take the scalar-loop parts of the one-loop Reggeon-Reggeon-gluon vertex and the one-loop gluon impact factor in the form given in Ref.~\cite{Fadin:2015zea}.
We checked these parts against tree amplitudes and our own one-loop diagrams with a scalar in the loop, the triangle and the vacuum polarization.
The convention of Ref.~\cite{Abreu:2024xoh} is $D=4-2\epsilon$ with expansion parameter $\alpha_s/\pi=2a/N_c$, so we use $-\epsilon$ there.
For three particles we integrate over the quark or scalar pair first, isolating the collinear pole in a counterterm.
After pole and end-point cancellation the signed sum at $\epsilon=0$ is integrable at zero, infinity, $p_A$, $p_B$ and $-1$ in the $z'$ plane.
We make two independent evaluations of the quark-loop integral over $z'$, each with a different partition of the plane and fixed product rules.
For the scalar integral we use only the rule whose partition has a polar cell at each singular point.
An increase in the number of nodes by a factor of more than two changes the value by less than $10^{-9}$ for both rules in the quark loop and for the rule used in the scalar loop.
We also evaluate the same integral over $z'$ in closed form for the signed sum~\eqref{eq:projection}, both for the quark loop and for the scalar loop.
The result in terms of dilogarithms and logarithms gives, after division by $i/2$, the coefficients of $b$ and $d$ in~\eqref{eq:parts}.
The two quadratures for the quark loop and the quadrature for the scalar loop agree with the corresponding closed forms in all digits printed.

We can compare the integrands for one configuration before taking the signed sum.
We set $\epsilon=0$ and exclude the points zero, infinity, $p_A$, $p_B$ and $-1$ in the plane of $z^\prime$.
At every other point the integrand of the unitarity cut in $s_{45}$ equals $i/2$ times the complex conjugate of the integrand of the two-Reggeon matrix element with one NLO impact factor.
This equality holds for the coefficient of $f$ in~\eqref{eq:normalcutf1} and for the corresponding coefficient of $n_s$ in the scalar loop.
The complex conjugate occurs because the helicity conventions here and in Appendix~\ref{sec:appimpact} are conjugate to each other.

The integrand of the matrix element in the measure of~\eqref{eq:pair} is the sum of two terms, one with the NLO impact factor at production vertex $A$ and the other with it at production vertex $B$.
The equality requires the full impact factor~\eqref{eq:ends}, including its term in $c_\mu$.
The reduced form~\eqref{eq:reducedimpact} gives the same signed sum but a different integrand.
We include the scalar contributions to $b$ and $d$ given in Sec.~\ref{sec:relation}.
The constant $c_\mu$ has a further term $-\frac89\,n_s$ from Eq.~(3.8) of Ref.~\cite{Fadin:2015zea}, absent from~\eqref{eq:fullkernel}.

The equality of the integrands for each configuration verifies~\eqref{eq:ncequality} for quark and scalar loops.
It also verifies the corresponding equality for these loops if we replace the signed sum by a component with nonzero unequal spins.
We compare both sides in the same helicity convention since complex conjugation reverses the signs of both conformal spins and of both values of $\nu$.
The integral for one configuration still requires the subtraction~\eqref{eq:subtraction}.
The recomputation and the calculation of Sec.~\ref{sec:projection} share the leading-power factorization, the quark-loop and scalar-loop parts of the one-loop Reggeon-Reggeon-gluon vertex, the definitions and the signed sum.
The comparison in~\eqref{eq:ncequality} checks $v_p$ with its factor $1-\chi_p$, its normalization relative to the Born term and the term $-b\,m\,\chi_p$.

We now show why the signed sum of $[\epsilon^0]\log(\mathcal A/\mathcal A^{\rm tree})$ has no imaginary part below the cut in $s_{45}$ at leading power through NLL (Sec.~\ref{sec:relation}).
The multi-Regge form of the real part at next-to-leading accuracy was derived for QCD amplitudes with a color octet and negative signature in every $t$ channel~\cite{Fadin:2006bj}.
The derivation in that work requires the multi-Regge form at one loop for every number of emitted gluons.
A derivation of the one-loop form is cited in Sec.~6 of Ref.~\cite{Fadin:2006bj} for one emitted gluon only.
We make the same assumption as in Refs.~\cite{Fadin:2006bj,Fadin:2015zea} that the one-loop form holds for more than one emitted gluon.
The result for the real part at next-to-leading accuracy requires this form for the two emitted gluons and for the gluons emitted in the intermediate states.
We use the result for the planar partial amplitude since the terms of positive signature are imaginary at this accuracy.
We take the signed sum~\eqref{eq:projection} of the finite part of the one-loop planar QCD amplitude over its tree value.
The one-loop form implies that the real part of this sum has no term at leading power.
We found numerically that the signed sum falls like $e^{-Y}$ for $Y$ up to 12.
This fall tests one necessary condition of the one-loop form at leading power.
We used exact momenta for our helicities with gluons~3 and 6 incoming and both outer rapidity gaps equal to the common $Y$.
The assumption of Sec.~\ref{sec:relation} is that the planar partial amplitude divided by its tree value is a function of the logarithms of the energies, with complex conjugate coefficients at reflected transverse momenta.
The representation in five terms used at next-to-leading accuracy for QCD amplitudes of definite signature~\cite{Fadin:2006bj,Fadin:2015zea} is a special case.
The step below uses this function only to first order in $i\pi$.
We also use unitarity in the outer invariants $s_{34}$ and $s_{56}$ for amplitudes of the multi-Regge form~\cite{Fadin:2006bj}.
We apply unitarity in $s_{34}$ and $s_{56}$ to the planar partial amplitude provided its color order fixes the order of the two Reggeized gluons.
The relevant channel is that of $q_1$ for $s_{34}$ and that of $q_3$ for $s_{56}$.
The production vertex outside the unitarity cut must also retain the factor it has in the amplitude itself.

We obtain each boundary value of the amplitude at leading power from this function of the logarithms of the energies.
The boundary values of the logarithm for a positive invariant are $\log(-s_{ij})=\log|s_{ij}|\mp i\pi$, with $-i\pi$ above the cut and $+i\pi$ below it.
Through NLL the part of $\mathcal A/\mathcal A^{\rm tree}$ odd in $i\pi$ contains one factor $i\pi$.
We denote the part of this ratio even in $i\pi$ by $\mathcal M$.
Let $\partial_{ij}$ denote the derivative with respect to $\log|s_{ij}|$.
Through NLL the odd part of $\mathcal A/\mathcal A^{\rm tree}$ is $i\pi(\partial_{45}-\partial_{12})\mathcal M$ below the cut in $s_{45}$ with $s_{12}$ above its cut.
Dividing this odd part by $\mathcal M$ gives the part of $\log(\mathcal A/\mathcal A^{\rm tree})$ odd in $i\pi$.
We choose the axis along which gluons~1 and 2 move and take rapidity to increase toward gluon~2.
In this frame the invariants at fixed transverse momenta depend only on the rapidities of gluons~3 to 6, which decrease in that order.
Thus $\partial_{45}-\partial_{12}$ equals $\partial_{34}+\partial_{56}$ minus the derivatives with respect to the rapidities of gluons~3 and 5.
The multi-Regge form of the real part gives the derivatives of $\mathcal M$ with respect to these rapidities.
The two derivatives equal $\mathcal M$ times $\omega(q_1)$ and $\omega(q_3)-\omega(q_2)$, respectively, where $\omega(q_i)$ is the trajectory of the Reggeized gluon of momentum $q_i$.
We obtain
\begin{equation}
\frac{(\partial_{45}-\partial_{12})\,\mathcal M}{\mathcal M}=\frac{\partial_{34}\mathcal M}{\mathcal M}+\frac{\partial_{56}\mathcal M}{\mathcal M}-\omega(q_1)+\omega(q_2)-\omega(q_3),\qquad \partial_{ij}=\frac{\partial}{\partial\log|s_{ij}|}\,.
\label{eq:onevertex}
\end{equation}
The first two terms on the right are proportional to the discontinuities in $s_{34}$ and $s_{56}$, since through NLL $-2\pi i\,\partial_{ij}\mathcal M$ is the part odd in $i\pi$ of the difference (the value of $\mathcal A/\mathcal A^{\rm tree}$ above the cut in $s_{ij}$ minus the value below it).
Consider the part of the discontinuity in $s_{34}$ odd in $i\pi$.
Through NLL only the real parts of amplitudes of the multi-Regge form enter the unitarity relation~\cite{Fadin:2006bj}.
To obtain this part of the discontinuity we integrate their product over the intermediate states.
Two Reggeized gluons occur only in the $t$ channel of $q_1$.
The dependence on $p_B$ comes from production vertex $B$, the factor of the outer Reggeized gluon of momentum $q_3$ with its trajectory, and the vertex of two gluons and one Reggeized gluon at that end.
Since none of these factors depends on the momenta of the intermediate states, we can take them outside the integral.
The same factors occur in the amplitude itself and thus cancel when we divide by $\mathcal M$.
The first term on the right of~\eqref{eq:onevertex} therefore depends only on $p_A$.
We interchange the two ends of the amplitude to apply the same argument to the discontinuity in $s_{56}$.
Two Reggeized gluons then occur only in the channel of $q_3$, and the second term depends only on $p_B$.
The trajectories $\omega(q_1)$ and $\omega(q_3)$ depend on one production vertex each, while $\omega(q_2)$ is common to the eight configurations.
The signed sum removes every term on the right of~\eqref{eq:onevertex} when the eight values share the regularization scheme, scales and kinematic quantities specified in Sec.~\ref{sec:relation}.
Reflection in the transverse plane preserves the eight configurations and their weights, so the signed sum is real for a function whose values at reflected transverse momenta are complex conjugates.
Thus in the signed sum of $[\epsilon^0]\log(\mathcal A/\mathcal A^{\rm tree})$ the imaginary part is the part odd in $i\pi$ and vanishes below the cut in $s_{45}$.

\providecommand{\href}[2]{#2}\begingroup\raggedright\endgroup

\end{document}

%% file: macros.tex
\newcommand{\Vstar}{0.355723646535}
\newcommand{\SlopeNfShort}{-2.585}
\newcommand{\LimitNf}{-6.4476530324}
\newcommand{\LimitGlue}{-9.2509804378}
\newcommand{\DistTwentyFour}{9.84}
\newcommand{\TauTenPercentShort}{23.2}
\newcommand{\TabSecondTauOne}{3.85}
\newcommand{\TabSecondTauTwo}{14.9}
\newcommand{\TabSecondTauEight}{142}
\newcommand{\TabSecondTauTwoRound}{15}
\newcommand{\NfourRealExact}{1.6600372922}
\newcommand{\UnitConnTargetShort}{-1.78648}
\newcommand{\UnitConnGlue}{-2.42825558}
\newcommand{\UnitConnFlav}{0.38506508}
\newcommand{\UnitConnGlueShort}{-2.42826}
\newcommand{\UnitConnFlavShort}{0.38507}
\newcommand{\SlopeVstarB}{-1.01158980672}
\newcommand{\UnitConnThreeGlue}{-1.41218119}
\newcommand{\UnitConnThreeFlav}{0.27683036}
\newcommand{\UnitDPartShort}{1.30019063}
\newcommand{\UnitCtwoB}{-4.27924817}
\newcommand{\UnitCthreeB}{-2.37787321}
\newcommand{\UnitCthreeD}{-0.46238295}
\newcommand{\UnitConnTwoB}{-0.68106350}
\newcommand{\UnitConnTwoD}{0.20693177}
\newcommand{\UnitShareB}{97.4}
\newcommand{\UnitConnThreeNfShort}{-0.95080}
\newcommand{\UnitInsThreeNf}{-1.028}
\newcommand{\UnitImpThreeNf}{0.077}
\newcommand{\SizeCouplingPhys}{0.0955}
\newcommand{\SizeTauPhys}{0.382}
\newcommand{\RhoSixty}{0.577}
\newcommand{\RapidityTenPercent}{464}
\newcommand{\SizeJumpYfourShort}{0.0156}
\newcommand{\SizeJumpYeightShort}{0.0174}
\newcommand{\SizeLinearPhysShort}{-0.17}
\newcommand{\SizeElementPhysShort}{-0.22}
\newcommand{\InputCoupling}{0.05}
\newcommand{\InputAlphaS}{0.2}
\newcommand{\UnitConnFourNfShort}{-0.22431}

%% file: conformal_spin_mixing.bbl
\begin{thebibliography}{10}

\bibitem{Fadin:2013sta}
V.S.~Fadin, R.~Fiore, L.N.~Lipatov and A.~Papa, \emph{{M{\"o}bius invariant
  BFKL equation for the adjoint representation in $N=4$ SUSY}},
  \href{https://doi.org/10.1016/j.nuclphysb.2013.05.024}{\emph{Nucl. Phys. B}
  {\bfseries 874} (2013) 230}
  [\href{https://arxiv.org/abs/1305.3395}{{\ttfamily 1305.3395}}].

\bibitem{Fadin:2011we}
V.S.~Fadin and L.N.~Lipatov, \emph{{BFKL equation for the adjoint
  representation of the gauge group in the next-to-leading approximation at
  $N=4$ SUSY}},
  \href{https://doi.org/10.1016/j.physletb.2011.11.048}{\emph{Phys. Lett. B}
  {\bfseries 706} (2012) 470}
  [\href{https://arxiv.org/abs/1111.0782}{{\ttfamily 1111.0782}}].

\bibitem{Fadin:2012my}
V.S.~Fadin, R.~Fiore and A.~Papa, \emph{{Difference between standard and
  quasi-conformal BFKL kernels}},
  \href{https://doi.org/10.1016/j.nuclphysb.2012.07.030}{\emph{Nucl. Phys. B}
  {\bfseries 865} (2012) 67} [\href{https://arxiv.org/abs/1206.5596}{{\ttfamily
  1206.5596}}].

\bibitem{Bartels:2008ce}
J.~Bartels, L.N.~Lipatov and A.~Sabio~Vera, \emph{{BFKL Pomeron, Reggeized
  gluons, and Bern-Dixon-Smirnov amplitudes}},
  \href{https://doi.org/10.1103/PhysRevD.80.045002}{\emph{Phys. Rev. D}
  {\bfseries 80} (2009) 045002}
  [\href{https://arxiv.org/abs/0802.2065}{{\ttfamily 0802.2065}}].

\bibitem{Abreu:2024xoh}
S.~Abreu, G.~De~Laurentis, G.~Falcioni, E.~Gardi, C.~Milloy and L.~Vernazza,
  \emph{{The two-loop Lipatov vertex in QCD}},
  \href{https://doi.org/10.1007/JHEP04(2025)161}{\emph{JHEP} {\bfseries 04}
  (2025) 161} [\href{https://arxiv.org/abs/2412.20578}{{\ttfamily
  2412.20578}}].

\bibitem{Falcioni:2021dgr}
G.~Falcioni, E.~Gardi, N.~Maher, C.~Milloy and L.~Vernazza,
  \emph{{Disentangling the Regge Cut and Regge Pole in Perturbative QCD}},
  \href{https://doi.org/10.1103/PhysRevLett.128.132001}{\emph{Phys. Rev. Lett.}
  {\bfseries 128} (2022) 132001}
  [\href{https://arxiv.org/abs/2112.11098}{{\ttfamily 2112.11098}}].

\bibitem{Bartels:2009vkz}
J.~Bartels, L.N.~Lipatov and A.~Sabio~Vera, \emph{{$N=4$ supersymmetric
  Yang-Mills scattering amplitudes at high energies: the Regge cut
  contribution}},
  \href{https://doi.org/10.1140/epjc/s10052-009-1218-5}{\emph{Eur. Phys. J. C}
  {\bfseries 65} (2010) 587} [\href{https://arxiv.org/abs/0807.0894}{{\ttfamily
  0807.0894}}].

\bibitem{Caron-Huot:2013fea}
S.~Caron-Huot, \emph{{When does the gluon reggeize?}},
  \href{https://doi.org/10.1007/JHEP05(2015)093}{\emph{JHEP} {\bfseries 05}
  (2015) 093} [\href{https://arxiv.org/abs/1309.6521}{{\ttfamily 1309.6521}}].

\bibitem{Fadin:2000kx}
V.S.~Fadin and D.A.~Gorbachev, \emph{{Nonforward color octet BFKL kernel}},
  \href{https://doi.org/10.1134/1.568320}{\emph{JETP Lett.} {\bfseries 71}
  (2000) 222}.

\bibitem{Fadin:1998jv}
V.S.~Fadin, R.~Fiore and A.~Papa, \emph{{Quark part of the nonforward BFKL
  kernel and the ``bootstrap'' for the gluon Reggeization}},
  \href{https://doi.org/10.1103/PhysRevD.60.074025}{\emph{Phys. Rev. D}
  {\bfseries 60} (1999) 074025}
  [\href{https://arxiv.org/abs/hep-ph/9812456}{{\ttfamily hep-ph/9812456}}].

\bibitem{Bartels:2012sw}
J.~Bartels, V.S.~Fadin, L.N.~Lipatov and G.P.~Vacca, \emph{{NLO corrections to
  the kernel of the BKP-equations}},
  \href{https://doi.org/10.1016/j.nuclphysb.2012.10.024}{\emph{Nucl. Phys. B}
  {\bfseries 867} (2013) 827}
  [\href{https://arxiv.org/abs/1210.0797}{{\ttfamily 1210.0797}}].

\bibitem{Ross:2008ur}
D.A.~Ross, \emph{{Perturbative estimates of the eigenfunctions of the
  non-forward BFKL kernel}},
  \href{https://doi.org/10.1016/j.physletb.2008.08.034}{\emph{Phys. Lett. B}
  {\bfseries 668} (2008) 233}
  [\href{https://arxiv.org/abs/0805.1004}{{\ttfamily 0805.1004}}].

\bibitem{Chirilli:2013kca}
G.A.~Chirilli and Y.V.~Kovchegov, \emph{{Solution of the NLO BFKL equation and
  a strategy for solving the all-order BFKL equation}},
  \href{https://doi.org/10.1007/JHEP06(2013)055}{\emph{JHEP} {\bfseries 06}
  (2013) 055} [\href{https://arxiv.org/abs/1305.1924}{{\ttfamily 1305.1924}}].

\bibitem{Lipatov:2010qg}
L.N.~Lipatov and A.~Prygarin, \emph{{Mandelstam cuts and lightlike Wilson loops
  in $\mathcal{N}=4$ supersymmetry}},
  \href{https://doi.org/10.1103/PhysRevD.83.045020}{\emph{Phys. Rev. D}
  {\bfseries 83} (2011) 045020}
  [\href{https://arxiv.org/abs/1008.1016}{{\ttfamily 1008.1016}}].

\bibitem{Lipatov:2010ad}
L.N.~Lipatov and A.~Prygarin, \emph{{BFKL approach and six-particle maximally
  helicity violating amplitude in $\mathcal{N}=4$ super Yang-Mills theory}},
  \href{https://doi.org/10.1103/PhysRevD.83.125001}{\emph{Phys. Rev. D}
  {\bfseries 83} (2011) 125001}
  [\href{https://arxiv.org/abs/1011.2673}{{\ttfamily 1011.2673}}].

\bibitem{Bondarenko:2015tba}
S.~Bondarenko and A.~Prygarin, \emph{{Hermitian separability and transition
  from singlet to adjoint BFKL equations in $\mathcal{N}=4$ super Yang-Mills
  Theory}},  \href{https://arxiv.org/abs/1510.00589}{{\ttfamily 1510.00589}}.

\bibitem{Bondarenko:2016tws}
S.~Bondarenko and A.~Prygarin, \emph{{On a residual freedom of the
  next-to-leading BFKL eigenvalue in color adjoint representation in planar
  $\mathcal{N}=4$ SYM}},
  \href{https://doi.org/10.1007/JHEP07(2016)081}{\emph{JHEP} {\bfseries 07}
  (2016) 081} [\href{https://arxiv.org/abs/1603.01093}{{\ttfamily
  1603.01093}}].

\bibitem{Fadin:2015zea}
V.S.~Fadin, M.G.~Kozlov and A.V.~Reznichenko, \emph{{Gluon Reggeization in
  Yang-Mills theories}},
  \href{https://doi.org/10.1103/PhysRevD.92.085044}{\emph{Phys. Rev. D}
  {\bfseries 92} (2015) 085044}
  [\href{https://arxiv.org/abs/1507.00823}{{\ttfamily 1507.00823}}].

\bibitem{Fadin:2014gra}
V.S.~Fadin and R.~Fiore, \emph{{Impact factors for Reggeon-gluon transition in
  $N=4$ SYM with large number of colours}},
  \href{https://doi.org/10.1016/j.physletb.2014.05.020}{\emph{Phys. Lett. B}
  {\bfseries 734} (2014) 86} [\href{https://arxiv.org/abs/1402.5260}{{\ttfamily
  1402.5260}}].

\bibitem{Fadin:2014yxa}
V.S.~Fadin, \emph{{Discontinuities of multi-Regge amplitudes}},
  \href{https://doi.org/10.1063/1.4915996}{\emph{AIP Conf. Proc.} {\bfseries
  1654} (2015) 070006} [\href{https://arxiv.org/abs/1412.3253}{{\ttfamily
  1412.3253}}].

\bibitem{Fadin:2015oda}
V.S.~Fadin and R.~Fiore, \emph{{Discontinuities of BFKL amplitudes and the BDS
  ansatz}}, \href{https://doi.org/10.1016/j.nuclphysb.2015.10.006}{\emph{Nucl.
  Phys. B} {\bfseries 901} (2015) 115}
  [\href{https://arxiv.org/abs/1507.06560}{{\ttfamily 1507.06560}}].

\bibitem{Lipatov:2010qf}
L.N.~Lipatov, \emph{{Analytic properties of high-energy production amplitudes
  in $N=4$ SUSY}},
  \href{https://doi.org/10.1007/s11232-012-0018-5}{\emph{Theor. Math. Phys.}
  {\bfseries 170} (2012) 166}
  [\href{https://arxiv.org/abs/1008.1015}{{\ttfamily 1008.1015}}].

\bibitem{Fadin:2006bj}
V.S.~Fadin, R.~Fiore, M.G.~Kozlov and A.V.~Reznichenko, \emph{{Proof of the
  multi-Regge form of QCD amplitudes with gluon exchanges in the NLA}},
  \href{https://doi.org/10.1016/j.physletb.2006.03.031}{\emph{Phys. Lett. B}
  {\bfseries 639} (2006) 74}
  [\href{https://arxiv.org/abs/hep-ph/0602006}{{\ttfamily hep-ph/0602006}}].

\bibitem{Liu:2026mcj}
Y.~Liu, Y.~Wu, Z.~Yang and Y.~Zhang, \emph{{Numerical two-loop six-gluon QCD
  amplitudes}},  \href{https://arxiv.org/abs/2612.28225}{{\ttfamily
  2612.28225}}.

\bibitem{Carrolo:2025agz}
S.~Carr{\^o}lo, D.~Chicherin, J.~Henn, Q.~Yang and Y.~Zhang,
  \emph{{Bootstrapping Six-Gluon QCD Amplitudes}},
  \href{https://doi.org/10.1103/k237-8ccq}{\emph{Phys. Rev. Lett.} {\bfseries
  136} (2026) 181602} [\href{https://arxiv.org/abs/2510.20565}{{\ttfamily
  2510.20565}}].

\bibitem{Carrolo:2026qpu}
S.~Carr{\^o}lo, D.~Chicherin, J.~Henn, Q.~Yang and Y.~Zhang, \emph{{QCD
  scattering amplitudes and prescriptive unitarity}},
  \href{https://doi.org/10.1007/JHEP08(2026)100}{\emph{JHEP} {\bfseries 08}
  (2026) 100} [\href{https://arxiv.org/abs/2602.02783}{{\ttfamily
  2602.02783}}].

\bibitem{Fadin:2025tez}
V.S.~Fadin, \emph{{On the Discontinuities of Multiparticle Amplitudes}},
  \href{https://doi.org/10.1134/S0021364025608048}{\emph{JETP Lett.} {\bfseries
  122} (2025) 203}.

\bibitem{Fadin:2015xjk}
V.S.~Fadin and R.~Fiore, \emph{{On Hermitian separability of the
  next-to-leading order BFKL kernel for the adjoint representation of the gauge
  group in the planar $N=4$ SYM}},
  \href{https://doi.org/10.1140/epjc/s10052-016-4046-4}{\emph{Eur. Phys. J. C}
  {\bfseries 76} (2016) 230}
  [\href{https://arxiv.org/abs/1512.08471}{{\ttfamily 1512.08471}}].

\bibitem{Bern:2005iz}
Z.~Bern, L.J.~Dixon and V.A.~Smirnov, \emph{{Iteration of planar amplitudes in
  maximally supersymmetric Yang-Mills theory at three loops and beyond}},
  \href{https://doi.org/10.1103/PhysRevD.72.085001}{\emph{Phys. Rev. D}
  {\bfseries 72} (2005) 085001}
  [\href{https://arxiv.org/abs/hep-th/0505205}{{\ttfamily hep-th/0505205}}].

\end{thebibliography}
